\documentclass[aps,prl,reprint,amsmath,amssymb,superscriptaddress]{revtex4-2}
\usepackage{graphicx}
\usepackage{dcolumn}
\usepackage{bm}
\usepackage{subfigure}
\usepackage{float}
\usepackage{color}
\usepackage{mathrsfs}
\usepackage{amstext}
\usepackage{booktabs}
\usepackage{siunitx}
\begin{document}


\title{Exploiting Network Dynamics for Distributed Quantum Sensing via Cyclic Causal Routing}


\author{Binke Xia}
\email{binke97@hku.hk}
\affiliation{QICI Quantum Information and Computation Initiative, School of Computing and Data Science, The University of Hong Kong, Pokfulam Road, Hong Kong, China}
\author{Yuxiang Yang}
\email{yuxiang@cs.hku.hk}
\affiliation{QICI Quantum Information and Computation Initiative, School of Computing and Data Science, The University of Hong Kong, Pokfulam Road, Hong Kong, China}



\begin{abstract}
Traditionally, distributed quantum sensing (DQS) focuses on using multipartite entanglement to surpass classical precision limits. By contrast, the network dynamics, including inter-node propagation and routing geometry, is either neglected or regarded as detrimental. Here, we establish network dynamics itself as a metrological resource for DQS. We identify a cyclic causal routing protocol as the key to activate the metrological power of network dynamics. Under suitable unitary propagation, the protocol attains optimal exponential scaling of accessible metrological information with the number of sensors. Under noisy propagation, the protocol can still surpass the optimal entanglement-based DQS benchmark for finite sensor numbers under dissipation and even retain a polynomial scaling advantage under diffusion. These results expand the metrological resources available for DQS and open a route toward practical quantum sensing networks in the noisy intermediate-scale quantum (NISQ) regime.
\end{abstract}


\maketitle


\paragraph{Introduction.} As quantum sensors become increasingly interconnected, quantum sensing networks offer new opportunities for precision measurement~\cite{Komar2014,PhysRevA.97.042337,PhysRevLett.120.080501,PhysRevLett.121.130503,Rubio_2020,Malia2022}. In particular, distributed quantum sensing (DQS) aims to estimate global functions of locally encoded parameters with precision beyond that of classical strategies~\cite{PhysRevLett.121.043604,Gessner_2020,Gross2021,Zhang_2021,Fadel_2025}. Existing DQS protocols rely heavily on multipartite entangled probes~\cite{PhysRevLett.132.210801}, including Greenberger--Horne--Zeilinger (GHZ) and other entangled photonic states~\cite{Liu_2021,PhysRevX.11.031009,Kim_2024,Liu:24}, as well as continuous-variable (CV) entangled states generated from squeezed light~\cite{Guo_2020,PhysRevLett.124.150502,XiaYi_2023}. These enhancements rely solely on the metrological information provided by fragile probes~\cite{Escher_2011,Demkowicz_2012}, while inter-node links are typically modeled as ideal or pure-loss channels, for the simple purpose of distributing the probes~\cite{PhysRevA.97.032329,PhysRevA.99.012328}. By contrast, network geometry and propagation have been shown to assist quantum communication~\cite{PhysRevLett.91.207901,Kristjansson2024,Pirandola2019} and enhance quantum computation~\cite{PhysRevLett.102.180501,Childs2013,Andrade2021}. These limitations of DQS and advances in quantum networks motivate a question: Can network dynamics serve as a metrological resource for DQS?

In this Letter, we develop a framework for general quantum sensing networks that establishes network dynamics as a metrological resource for DQS through the accumulation of interleaved propagation--sensing responses. To exploit this resource, we propose a cyclic causal routing (CCR) protocol in a decentralized sensing network. By eliminating nuisance-induced information loss, CCR makes the dynamical enhancement fully accessible, enabling information scaling beyond the quadratic benchmark of entanglement-based DQS and even exponential growth under suitable unitary propagation. The protocol retains practical advantages in noisy networks, preserving a polynomial scaling advantage under random-displacement diffusion and surpassing the quadratic benchmark over a finite range of sensor numbers even under pure attenuation.

\paragraph{Network dynamics as a resource.} In a general quantum sensing network with $M$ sensors, each sensor holds a local parameter and is queried once per trial by one of $K$ probe subsystems ($1\le K\le M$). The parameters $\bm{\theta}=(\theta_{1},\dots,\theta_{M})^{\mathsf{T}}$ are encoded into a joint input state $\rho_{\mathrm{in}}^{(\mathrm{net})}\in\mathcal{D}(\mathscr{H}_{\mathrm{net}})$ on network Hilbert space $\mathscr{H}_{\mathrm{net}}=\bigotimes_{a=1}^{K}\mathscr{H}_{a}$, where $\mathscr{H}_{a}\simeq\mathscr{H}$. The probe subsystems may be correlated. Local sensing is described by $\mathcal{U}_{\theta}=\mathrm{e}^{\theta\mathcal{H}_{S}}$, where $\mathcal{H}_{S}(\cdot)=-\mathrm{i}[H_{S},\cdot]$ for a sensing Hamiltonian $H_{S}$ on $\mathscr{H}$. The inter-node propagation is described by a parameter-independent quantum dynamical semigroup $\mathcal{P}_{\tau}=\mathrm{e}^{\tau\mathcal{L}_{P}}$, where $\tau\ge0$ is the propagation depth and $\mathcal{L}_{P}$ is a Lindblad generator~\cite{Gorini1976,Lindblad1976}. Both channels map $\mathcal{D}(\mathscr{H})$ into itself.

For a fixed routing configuration, let $a(j)$ identify the probe subsystem interrogating sensor $j$. We write $\mathcal{A}^{(j)}=\mathcal{A}^{[a(j)]}=\mathcal{I}_{1}\otimes\cdots\otimes\mathcal{A}\otimes\cdots\otimes\mathcal{I}_{K}$ for a local superoperator embedded in tensor factor $a(j)$, where $\mathcal{I}_{k}$ is the identity superoperator on factor $k$. In particular, $\mathcal{U}_{\theta_{j}}^{(j)}$ acts as $\mathcal{U}_{\theta_{j}}$ on probe $a(j)$ and as the identity on the other probe subsystems. Choose a permutation $\pi$ of the sensor labels compatible with the network's querying order. The output is $\rho_{\mathrm{out}}^{(\mathrm{net})}=\Phi_{\bm{\theta}}^{(\mathrm{net})}(\rho_{\mathrm{in}}^{(\mathrm{net})})$, with the network channel $\Phi_{\bm{\theta}}^{(\mathrm{net})}=\mathcal{P}_{M}^{(\mathrm{net})}\allowbreak\mathcal{U}_{\theta_{\pi(M)}}^{(\pi(M))}\allowbreak\mathcal{P}_{M-1}^{(\mathrm{net})}\cdots\allowbreak\mathcal{U}_{\theta_{\pi(1)}}^{(\pi(1))}\allowbreak\mathcal{P}_{0}^{(\mathrm{net})}$~\cite{PhysRevA.80.022339}. Here $\mathcal{P}_{m}^{(\mathrm{net})}$ describes propagation between consecutive sensing events for $1\le m<M$, while $\mathcal{P}_{0}^{(\mathrm{net})}$ and $\mathcal{P}_{M}^{(\mathrm{net})}$ include propagation before the first and after the last query. Each global propagation channel is a tensor product of independent local link channels, with identity action on idle factors. All network maps act on $\mathcal{D}(\mathscr{H}_{\mathrm{net}})$. Sensing channels on distinct factors commute, so this representation also includes parallel sensing.

We estimate weak signals locally around $\bm{\theta}=\bm{0}$. At this point, all sensing channels become identities, defining the reference propagation $\mathcal{P}^{(\mathrm{net})}=\Phi_{\bm{0}}^{(\mathrm{net})}=\mathcal{P}_{M}^{(\mathrm{net})}\cdots\mathcal{P}_{0}^{(\mathrm{net})}$ and state $\rho_{0}^{(\mathrm{net})}=\mathcal{P}^{(\mathrm{net})}(\rho_{\mathrm{in}}^{(\mathrm{net})})$. The quantum Fisher information matrix (QFIM)~\cite{Liu_2020} is the Gram matrix $[\mathcal{Q}_{\bm{\theta}}]_{ij}=\langle T_{i},T_{j}\rangle_{\rho_{0}^{(\mathrm{net})},\mathrm{SLD}}$ of the local tangents $T_{j}=\partial_{\theta_{j}}\rho_{\mathrm{out}}^{(\mathrm{net})}|_{\bm{0}}$ in the symmetric logarithmic derivative (SLD) metric~\cite{PhysRevLett.72.3439} defined in the End Matter.

The target of DQS is to estimate a linear combination of local parameters, typically the global average $\bar{\theta}=M^{-1}\sum_{j=1}^{M}\theta_{j}$. The common-shift tangent $T_{\bar{\theta}}=\sum_{j}T_{j}$ determines potential information, i.e. pure QFI $\mathcal{Q}_{\bar{\theta};\bar{\theta}}=\|T_{\bar{\theta}}\|_{\rho_{0}^{(\mathrm{net})},\mathrm{SLD}}^{2}=\langle T_{\bar{\theta}},T_{\bar{\theta}}\rangle_{\rho_{0}^{(\mathrm{net})},\mathrm{SLD}}$ for estimating the target. The unknown differences $\xi_{\mathrm{N},j}=\theta_{j}-\bar{\theta}$ are nuisance parameters. Their tangents span $\mathcal{N}=\mathrm{span}\{T_{j}-T_{M}:j\ne M\}$, the image of parameter variations that leave the average unchanged. Only the target component orthogonal to this space remains distinguishable, giving the accessible information~\cite{Suzuki_2020_Nuisance,PhysRevX.10.031023}
\begin{equation}
	\mathcal{Q}_{\bar{\theta}|\bm{\xi}_{\mathrm{N}}} = \left\|(\mathbb{I}-\Pi_{\mathcal{N}})T_{\bar{\theta}}\right\|_{\rho_{0}^{(\mathrm{net})},\mathrm{SLD}}^{2}, \label{eq:1}
\end{equation}
where $\Pi_{\mathcal{N}}$ is the SLD-orthogonal projection. This partial QFI determines the locally attainable quantum Cram\'er--Rao bound $\mathrm{Var}(\hat{\bar{\theta}})\ge[\nu\mathcal{Q}_{\bar{\theta}|\bm{\xi}_{\mathrm{N}}}]^{-1}$ for $\nu$ independent repetitions. The geometric construction and attainability are detailed in the End Matter and Supplemental Materials.

To compare metrological resources across networks, we require the input information of each bare sensing interaction to be bounded,
\begin{equation}
	\left\|\mathcal{H}_{S}^{(j)}(\rho_{\mathrm{in}}^{(\mathrm{net})})\right\|_{\rho_{\mathrm{in}}^{(\mathrm{net})},\mathrm{SLD}}^{2}\le q_{0}, \label{eq:2}
\end{equation}
where $q_{0}$ is an $M$-independent budget for every sensor. This constraint bounds the metrological information provided by the input probe. Without propagation, $T_{j}=\mathcal{H}_{S}^{(j)}(\rho_{\mathrm{in}}^{(\mathrm{net})})$, so the triangle inequality gives $\mathcal{Q}_{\bar{\theta}|\bm{\xi}_{\mathrm{N}}}\le\mathcal{Q}_{\bar{\theta};\bar{\theta}}\le M^{2}q_{0}$. Identical aligned responses saturating Eq.~\eqref{eq:2} attain the quadratic benchmark $M^{2}q_{0}$.

Propagation modifies the sensing responses through the nested commutators~\cite{3jlc-lb5c}
\begin{equation}
	\mathcal{C}_{r}=\mathrm{ad}_{\mathcal{L}_{P}}^{r}(\mathcal{H}_{S}), \label{eq:3}
\end{equation}
with $\mathcal{C}_{0}=\mathcal{H}_{S}$. Define the network input responses $V_{r}^{(j)}=\mathcal{C}_{r}^{(j)}(\rho_{\mathrm{in}}^{(\mathrm{net})})$, where $\mathcal{C}_{r}^{(j)}=\mathcal{C}_{r}^{[a(j)]}$. The hierarchy has depth $R$ if $\mathcal{C}_{R}\ne0$ and $\mathcal{C}_{R+1}=0$, and $R=\infty$ if it does not terminate. Expressing each local tangent at the input gives
\begin{equation}
	T_{j}=\sum_{r=0}^{R}\frac{(-l_{j})^{r}}{r!}\mathcal{P}^{(\mathrm{net})}\left(V_{r}^{(j)}\right),
	\label{eq:4}
\end{equation}
where $l_{j}$ is the propagation depth accumulated by probe $a(j)$ before querying sensor $j$. Propagation also couples sensing to higher commutator responses, so bare-sensing sensitivity alone does not determine the dynamical resource. Each commutator quantifies the additional sensing response generated from the preceding one under propagation. We assume this local conversion is bounded by
\begin{align}
	&\left\|\mathcal{P}^{(\mathrm{net})}\left(V_{r+1}^{(j)}\right)\right\|_{\rho_{0}^{(\mathrm{net})},\mathrm{SLD}} \nonumber\\
	&\qquad\le\Omega\left\|\mathcal{P}^{(\mathrm{net})}\left(V_{r}^{(j)}\right)\right\|_{\rho_{0}^{(\mathrm{net})},\mathrm{SLD}},
	\label{eq:5}
\end{align}
with $\Omega\ge0$ independent of $M$, $r$, and $j$. Physically, this assumption bounds all propagated commutator responses relative to the propagated bare-sensing response, whose retained information is in turn bounded by the input budget through SLD monotonicity~\cite{Petz1996}, $\|\mathcal{P}^{(\mathrm{net})}(V_{0}^{(j)})\|_{\rho_{0}^{(\mathrm{net})},\mathrm{SLD}}^{2} \le q_{0}$. (See Supplemental Materials for details.) Together, Eqs.~\eqref{eq:2} and \eqref{eq:5} isolate the bare-sensing response, allowing us to focus on the enhancement supplied genuinely by network dynamics.

\begin{figure}[htb]
	\centering
	\includegraphics[width=\linewidth]{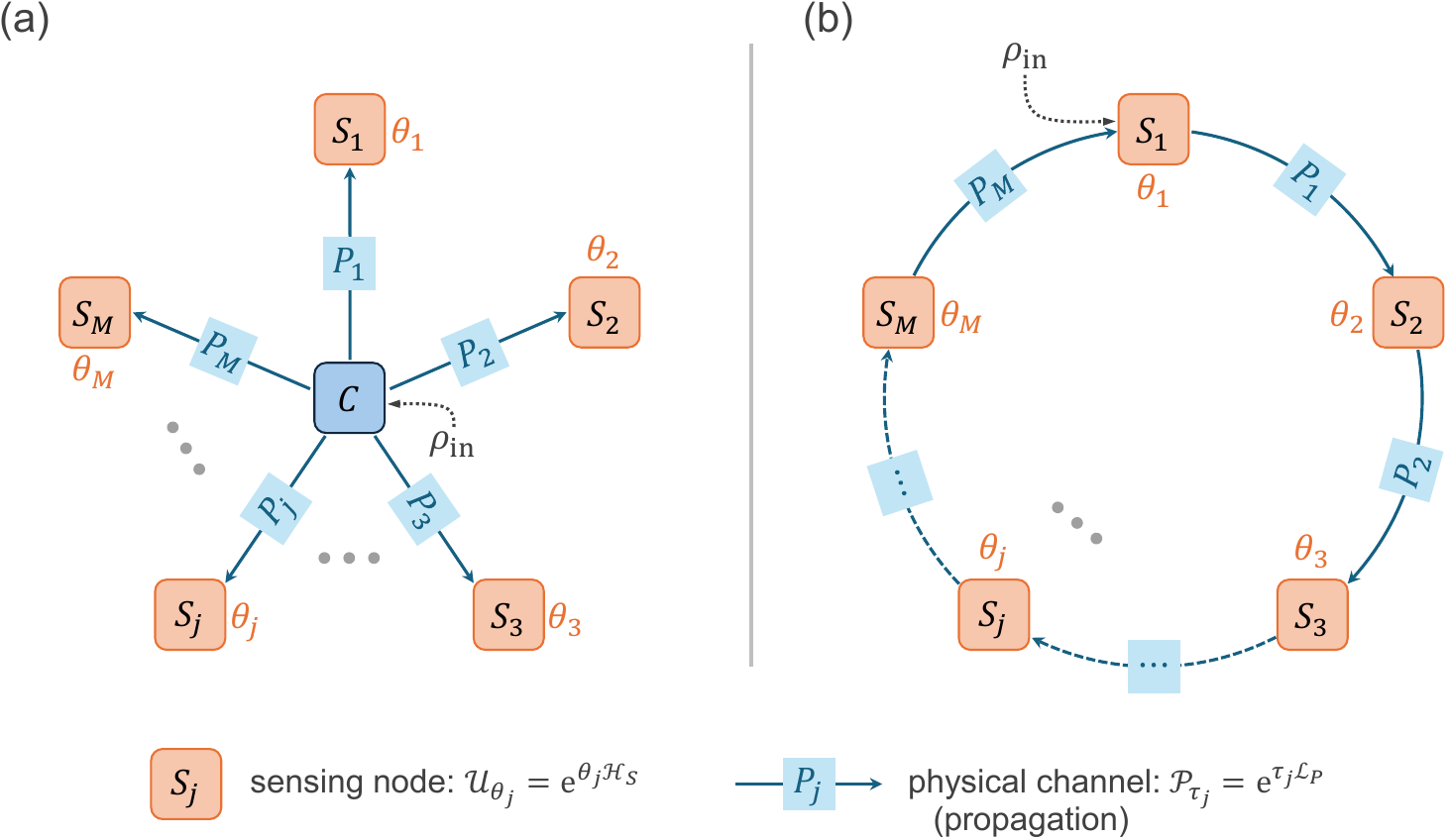}
	\caption{\label{fig:1} Representative network architectures for distributed sensing. (a) A star-type network distributes probe subsystems from the hub $C$, with propagation preceding sensing on each branch. (b) A cyclic network interleaves propagation with successive sensing queries by a single probe. The illustrated route starts at $S_{1}$ and includes the final return channel. Each sensor encodes $\theta_{j}$ through $\mathcal{U}_{\theta_{j}}$, and each physical link implements $\mathcal{P}_{\tau_{j}}$. In (b), $\tau_{j}$ labels the edge leaving $S_{j}$.}
\end{figure}

Fig.~\ref{fig:1} contrasts two representative architectures. The star-type network commonly used in DQS distributes probe subsystems from a central hub, where inter-node connectivity is concentrated. By contrast, the cyclic network routes a single probe through all sensors, with every node having the same degree. These centralized and decentralized geometries differ in how they interleave propagation and sensing, and hence in their dynamical resources.

In the star-type network, $K=M$ and $a(j)=j$. Propagation precedes sensing on each branch, so $\mathcal{P}_{0}^{(\mathrm{star})}=\mathcal{P}_{\bm{\tau}}^{(\mathrm{star})}=\bigotimes_{j=1}^{M}\mathcal{P}_{\tau_{j}}$ and $\mathcal{P}_{m}^{(\mathrm{star})}=\mathcal{I}^{\otimes M}$ for $m\ge1$. The network channel reduces to $\Phi_{\bm{\theta}}^{(\mathrm{star})}=\mathcal{U}_{\bm{\theta}}^{(\mathrm{star})}\mathcal{P}_{\bm{\tau}}^{(\mathrm{star})}$, where $\mathcal{U}_{\bm{\theta}}^{(\mathrm{star})}=\bigotimes_{j=1}^{M}\mathcal{U}_{\theta_{j}}$. The preceding-query depths are $l_{j}=\tau_{j}$. For fixed equal branch depths $\tau_{j}=\tau$, the resource constraints give
\begin{equation}
	\mathcal{Q}_{\bar{\theta}|\bm{\xi}_{\mathrm{N}}}^{(\mathrm{star})} \le \mathcal{Q}_{\bar{\theta};\bar{\theta}}^{(\mathrm{star})}
	\le M^{2}q_{0}\left[\sum_{r=0}^{R}\frac{(\Omega\tau)^{r}}{r!}\right]^{2}.
	\label{eq:6}
\end{equation}
Together with the attainable examples in the End Matter, Eq.~\eqref{eq:6} establishes the optimal scaling $\Theta(M^{2})$, enabled by multipartite correlated inputs. For product inputs, SLD orthogonality of the local tangents replaces $M^{2}$ by $M$, giving the optimal scaling $\Theta(M)$. For $R=\infty$, the bound in Eq.~\eqref{eq:6} becomes $M^{2}q_{0}\mathrm{e}^{2\Omega\tau}$. Thus, relative to the bare-sensing benchmarks, the enhancement from star-type network dynamics is fixed by the depth of an individual branch.

The cyclic network instead uses $K=1$, with channel $\Phi_{\bm{\theta}}^{(\mathrm{cyc},s)}=\mathcal{P}_{\tau_{s-1}}\mathcal{U}_{\theta_{s-1}}\cdots\mathcal{P}_{\tau_{s}}\mathcal{U}_{\theta_{s}}$ for a route starting at sensor $s$ and including the final return. The embeddings reduce to single-probe superoperators, with $\mathcal{H}_{S}^{(j)}=\mathcal{H}_{S}$, $\mathcal{C}_{r}^{(j)}=\mathcal{C}_{r}$, and $V_{r}^{(j)}=V_{r}=\mathcal{C}_{r}(\rho_{\mathrm{in}}^{(\mathrm{cyc})})$. With equal edge depths $\tau_{j}=\tau$, the total depth is $\Gamma=M\tau$ and $\rho_{0}^{(\mathrm{cyc})}=\mathcal{P}_{\Gamma}(\rho_{\mathrm{in}}^{(\mathrm{cyc})})$. The depths $l_{j}^{(s)}$ preceding the queries run through $0,\tau,\dots,(M-1)\tau$, with $l_{s}^{(s)}=0$. Hence,
\begin{equation}
	T_{\bar{\theta}}^{(\mathrm{cyc},s)}
	=\sum_{r=0}^{R}\frac{(-1)^{r}u_{r}}{r!}\mathcal{P}_{\Gamma}(V_{r}), \label{eq:7}
\end{equation}
where $u_{r}=\sum_{j}[l_{j}^{(s)}]^{r}=\tau^{r}\sum_{\ell=0}^{M-1}\ell^{r}$ is independent of $s$. For finite $R$, the route moments give
\begin{equation}
	\mathcal{Q}_{\bar{\theta};\bar{\theta}}^{(\mathrm{cyc},s)} \le M^{2}q_{0}\left[\sum_{r=0}^{R}\frac{(\Omega\Gamma)^{r}}{(r+1)!}\right]^{2}.
	\label{eq:8}
\end{equation}
At fixed $\tau$ and $R$, the highest route moment supplies an additional factor $\Gamma^{2R}$, yielding the optimal scaling $\Theta(M^{2R+2})$ of potential information. For a nonterminating hierarchy, the exact discrete depths give
\begin{equation}
	\mathcal{Q}_{\bar{\theta};\bar{\theta}}^{(\mathrm{cyc},s)}
	\le q_{0}\left[\frac{\mathrm{e}^{\Omega\tau M}-1}{\mathrm{e}^{\Omega\tau}-1}\right]^{2}, \label{eq:9}
\end{equation}
which grows exponentially at fixed $\Omega\tau>0$. The cycle thus converts accumulated propagation into potential metrological information beyond the bare-sensing and star-type benchmarks.

Fixed routing, however, gives different sensors unequal propagation histories. Their tangent differences span $\mathcal{N}^{(\mathrm{cyc},s)}$, so all local tangents have the same projection onto its orthogonal complement. Since the first query precedes all propagation, $T_{s}^{(\mathrm{cyc},s)}=\mathcal{P}_{\Gamma}(V_{0})$, and
\begin{align}
	\mathcal{Q}_{\bar{\theta}|\bm{\xi}_{\mathrm{N}}}^{(\mathrm{cyc},s)} &= M^{2}\left\|(\mathbb{I}-\Pi_{\mathcal{N}^{(\mathrm{cyc},s)}})\mathcal{P}_{\Gamma}(V_{0})\right\|_{\rho_{0}^{(\mathrm{cyc})},\mathrm{SLD}}^{2} \nonumber\\
	&\le M^{2}q_{0}.
	\label{eq:11}
\end{align}
This bound applies at any commutator depth, limiting fixed routing to the optimal scaling $\Theta(M^{2})$. Nuisance projection removes the propagation-dressed contribution, leaving the potential enhancement inaccessible.

\paragraph{Cyclic causal routing.} To recover the potential information, we introduce cyclic causal routing (CCR) on a homogeneous cyclic network. Through network symmetrization, CCR gives every local tangent the same overlap with the target tangent, ensuring target--nuisance orthogonality.

\begin{figure}[htb]
	\centering
	\includegraphics[width=\linewidth]{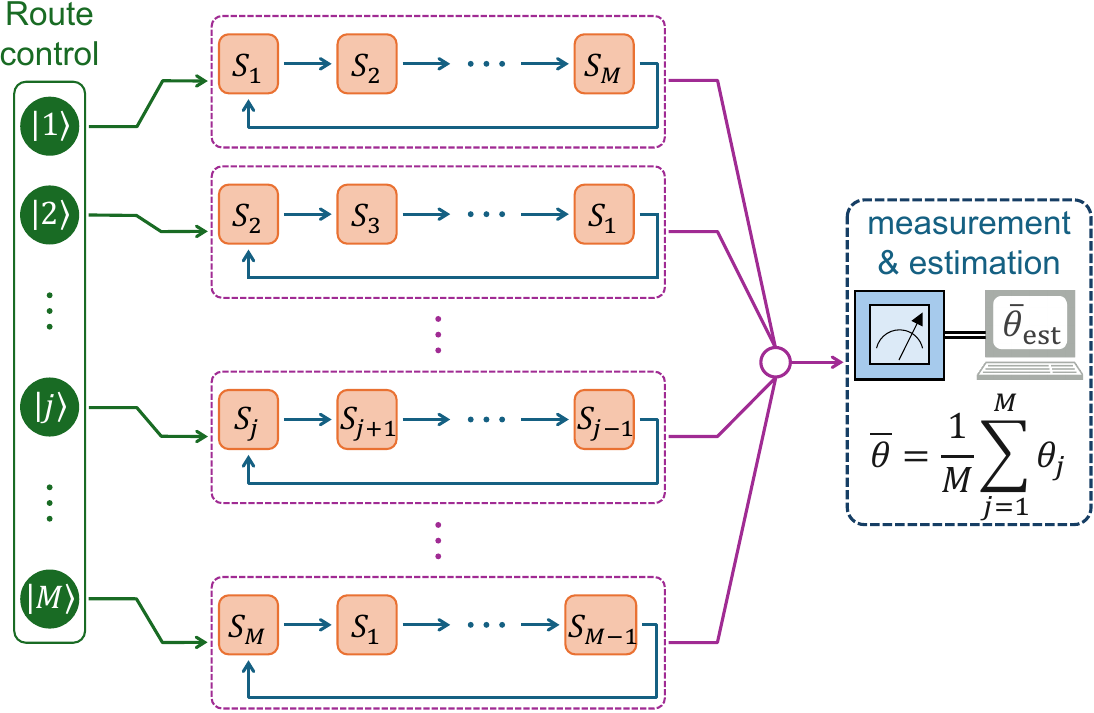}
	\caption{\label{fig:2} Cyclic causal routing. A classical control selects the starting sensor and a single probe traverses the directed cycle.}
\end{figure}

As shown in Fig.~\ref{fig:2}, we use a classical routing control $\rho_{\mathrm{con}}=\sum_{s=1}^{M}p_{s}|s\rangle\langle s|$ to probabilistically select the starting node, where $p_{s}=1/M$ for our average target. The same input $\rho_{\mathrm{in}}^{(\mathrm{cyc})}$ is used for every route, and the probe queries each sensor once before returning. Retaining the route label gives $\Phi_{\bm{\theta}}^{(\mathrm{CCR})}(\rho_{\mathrm{in}}^{(\mathrm{cyc})})=\allowbreak M^{-1}\sum_{s=1}^{M}|s\rangle\langle s|\otimes\rho_{\mathrm{out}}^{(\mathrm{cyc},s)}$, where $\rho_{\mathrm{out}}^{(\mathrm{cyc},s)}=\Phi_{\bm{\theta}}^{(\mathrm{cyc},s)}(\rho_{\mathrm{in}}^{(\mathrm{cyc})})$. The reference state is $\rho_{0}^{(\mathrm{CCR})}=\rho_{\mathrm{con}}\otimes\rho_{0}^{(\mathrm{cyc})}$. The local and target tangents are $T_{j}^{(\mathrm{CCR})}=M^{-1}\sum_{s}|s\rangle\langle s|\otimes T_{j}^{(\mathrm{cyc},s)}$ and $T_{\bar{\theta}}^{(\mathrm{CCR})}=M^{-1}\sum_{s}|s\rangle\langle s|\otimes T_{\bar{\theta}}^{(\mathrm{cyc},s)}$. Equal edge depths make the route target tangent independent of $s$, while $\sum_{s}T_{j}^{(\mathrm{cyc},s)}$ equals this same target tangent for every $j$. The block structure then gives
\begin{equation}
	\left\langle T_{\bar{\theta}}^{(\mathrm{CCR})},T_{j}^{(\mathrm{CCR})}\right\rangle_{\rho_{0}^{(\mathrm{CCR})},\mathrm{SLD}}=\frac{1}{M}\mathcal{Q}_{\bar{\theta};\bar{\theta}}^{(\mathrm{cyc},s)}, \label{eq:12}
\end{equation}
which implies target--nuisance orthogonality, $T_{\bar{\theta}}^{(\mathrm{CCR})}\perp_{\mathrm{SLD}}\mathcal{N}^{(\mathrm{CCR})}$. This follows from permutation symmetrization, a general method for symmetrizing DQS networks (see Supplemental Materials). CCR therefore makes the full potential information accessible,
\begin{equation}
	\mathcal{Q}_{\bar{\theta}|\bm{\xi}_{\mathrm{N}}}^{(\mathrm{CCR})} 	= \mathcal{Q}_{\bar{\theta};\bar{\theta}}^{(\mathrm{CCR})} 	= \mathcal{Q}_{\bar{\theta};\bar{\theta}}^{(\mathrm{cyc},s)}. \label{eq:13}
\end{equation}

\begin{table}[htb]
	\caption{\label{tab:1} Optimal scalings of accessible information at fixed $q_{0}$, $\Omega$, and $\tau$.}
	\centering
	\small
	\setlength{\tabcolsep}{4pt}
	\renewcommand{\arraystretch}{1.15}
	\begin{tabular*}{\columnwidth}
		{@{\extracolsep{\fill}}lcc@{}}
		\toprule
		Network and protocol & Finite $R$ & $R\to\infty$ \\
		\midrule
		Star-type, correlated input
		& $\Theta(M^{2})$ & $\Theta(M^{2})$ \\
		Star-type, product input
		& $\Theta(M)$ & $\Theta(M)$ \\
		Cyclic, fixed routing
		& $\Theta(M^{2})$ & $\Theta(M^{2})$ \\
		Cyclic, CCR
		& $\Theta(M^{2R+2})$
		& $\Theta(\mathrm{e}^{2\Omega\tau M})$ \\
		\bottomrule
	\end{tabular*}
\end{table}

Table~\ref{tab:1} compares the optimal scalings of accessible information for different DQS protocols under the same resource constraints. CCR activates the dynamical enhancement of cyclic networks, enabling superquadratic and even exponential information scaling. These scalings are attainable with optimal probe states and suitable unitary propagation. End Matter gives two examples. Translation propagation $H_{P}=gP$ with $H_{S}=X^{R+1}$ realizes the polynomial enhancement $\Theta(M^{2R+2})$ of CCR. Squeezing propagation $H_{P}=\kappa(XP+PX)/2$ with $H_{S}=X$ attains the exponential bound, giving $\Theta(\mathrm{e}^{2\Omega\tau M})$.

\paragraph{CCR advantages with noisy links.} To illustrate the practical advantages of CCR in noisy sensing networks, we investigate quadratic-phase sensing $H_{S}=X^{2}$ with random-displacement propagation and displacement sensing $H_{S}=X$ with pure attenuation propagation. We use pure Gaussian inputs with $[X,P]=\mathrm{i}$~\cite{RevModPhys.84.621}. The zero-mean single-mode probe $|\psi_{v}\rangle$ has position variance $v$, momentum variance $1/(4v)$, and zero symmetrized cross covariance. Both cyclic protocols use $|\psi_{v}\rangle$, while the product star uses $|\psi_{v}\rangle^{\otimes M}$. The correlated input of the star-type network is an $M$-mode Gaussian state $|\Psi_{v,\beta}\rangle$ with position and momentum covariance matrices $C_{X}=v[\beta I+(1-\beta)\bm{1}\bm{1}^{\mathsf{T}}]$, $C_{P}=\frac{1}{4}C_{X}^{-1}$, and $C_{XP}=0$, where $0<\beta<1$ controls the relative-position fluctuations. These inputs share the same input budget $q_{0}=4v$ for displacement sensing $H_{S}=X$ and $q_{0}=8v^{2}$ for quadratic-phase sensing $H_{S}=X^{2}$.

\begin{figure}[htb]
	\centering
	\includegraphics[width=\linewidth]{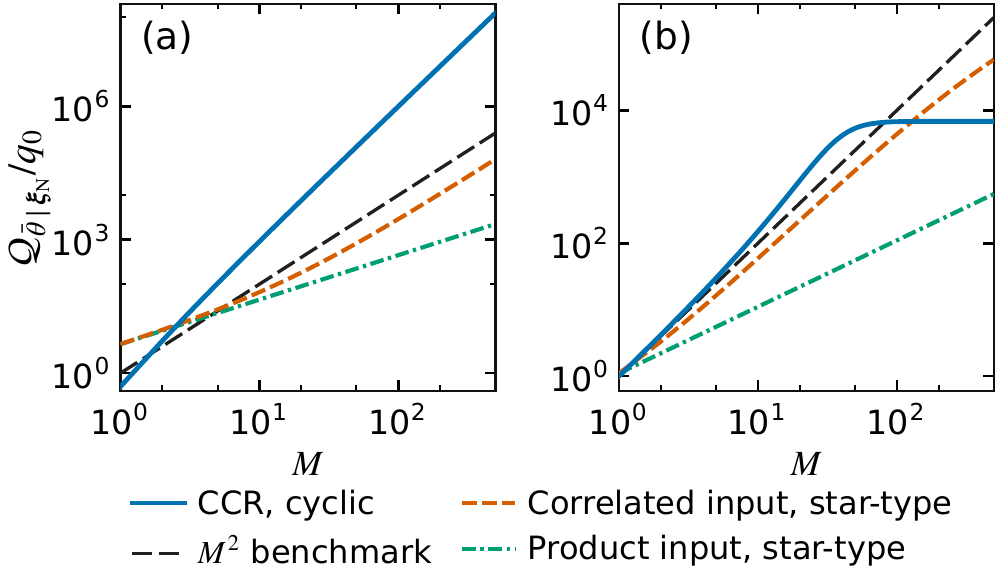}
	\caption{\label{fig:3} Normalized accessible information $\mathcal{Q}_{\bar{\theta}|\bm{\xi}_{\mathrm{N}}}/q_{0}$ for CCR and star-type networks with correlated and product Gaussian inputs, versus sensor number $M$. (a) Random-displacement propagation with $H_{S}=X^{2}$, $\chi=1$, and $v=1$. (b) Pure attenuation with $H_{S}=X$, $v=0.025$, and $\eta=0.9$. Both panels use $\beta=1/2$ and show the quadratic benchmark $M^{2}q_{0}$.}
\end{figure}

In an open-system network, nonunitary propagation typically reduces the information retained in the propagated bare-sensing response $\mathcal{P}^{(\mathrm{net})}(V_{0}^{(j)})$ and degrades the ideal scaling $\Theta(M^{2R+2})$. Under diffusion, however, the input information decays polynomially, so part of the scaling enhancement survives. We consider random-displacement diffusion generated by the Lindbladian $\mathcal{L}_{P}(\rho)=-d[P,[P,\rho]]/2$. Together with the sensing Hamiltonian $H_{S}=X^{2}$, this gives a commutator hierarchy of depth $R=1$. The quadratic phase produces a momentum shear. Diffusion broadens the position distribution sampled by later sensors, thereby strengthening their sensing responses and giving the accessible CCR information
\begin{equation}
	\mathcal{Q}_{\bar{\theta}|\bm{\xi}_{\mathrm{N}}}^{(\mathrm{CCR})} = M^{2}q_{0}\frac{[1+\chi(M-1)]^{2}}{1+\chi M}, \label{eq:15}
\end{equation}
where $\chi=d\tau/(2v)$, yielding the asymptotic scaling $\mathcal{Q}_{\bar{\theta}|\bm{\xi}_{\mathrm{N}}}^{(\mathrm{CCR})}\sim M^{3}q_{0}\chi$. Fig.~\ref{fig:3}(a) illustrates this result for $\chi=1$, $v=1$, and $\beta=1/2$, together with the correlated and product inputs in the star-type network and the quadratic benchmark $M^{2}q_{0}$.

\begin{figure}[htb]
	\centering
	\includegraphics[width=\linewidth]{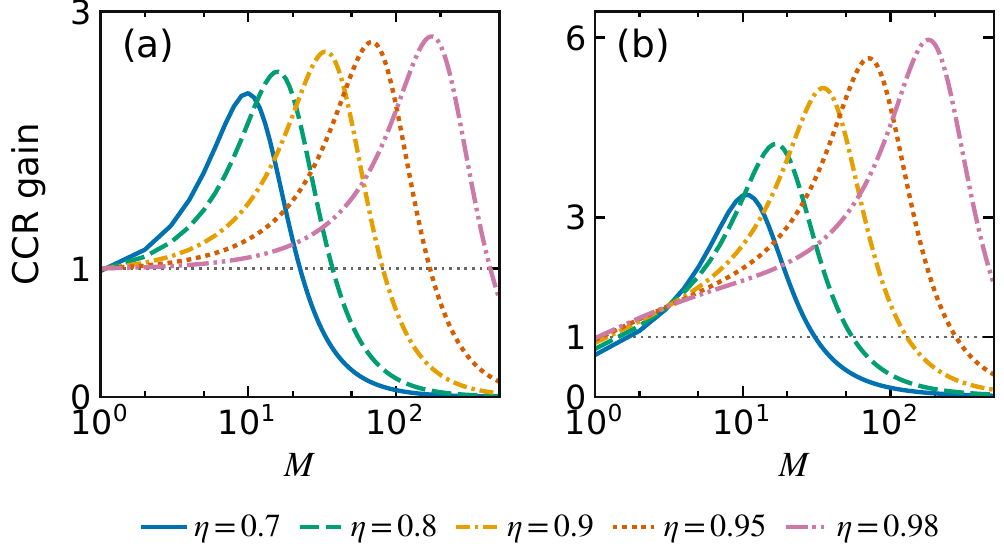}
	\caption{\label{fig:4} CCR information gain under pure attenuation relative to (a) $M^{2}q_{0}$ and (b) the star-type network with correlated input. Here $v=0.025$ and $\beta=1/2$. Curves correspond to the link transmissivities $\eta=0.7, 0.8, 0.9, 0.95, 0.98$. Horizontal dotted lines mark unit gain.}
\end{figure}

Dissipative propagation typically causes exponential loss of input information, so the CCR scaling advantage does not persist as $M$ increases. Nevertheless, CCR can outperform both the quadratic benchmark $M^{2}q_{0}$ and the correlated star over a finite range of sensor numbers. We consider pure attenuation generated by the Lindbladian $\mathcal{L}_{P}(\rho)=\gamma(a\rho a^{\dagger}-\frac{1}{2}\{a^{\dagger}a,\rho\})$, where $a=(X+\mathrm{i}P)/\sqrt{2}$ and $\gamma>0$ is the attenuation rate. With $H_{S}=X$, the nested commutators satisfy $\mathcal{C}_{r}=(-\gamma/2)^{r}\mathcal{H}_{S}$, giving a nonterminating hierarchy $R=\infty$. Denoting the single-link transmissivity by $\eta=\mathrm{e}^{-\gamma\tau}$, the accessible CCR information is
\begin{equation}
	\mathcal{Q}_{\bar{\theta}|\bm{\xi}_{\mathrm{N}}}^{(\mathrm{CCR})} = \frac{q_{0}\eta(1-\eta^{M/2})^{2}}{(1-\sqrt{\eta})^{2}\left[\eta^{M}+\frac{q_{0}}{2}(1-\eta^{M})\right]}. \label{eq:16}
\end{equation}
Although the input information decays exponentially with total propagation depth, the accumulated sensing response can still yield an accessible information gain beyond the quadratic benchmark. For $q_{0}<1$, sufficiently weak single-link attenuation allows CCR to surpass $M^{2}q_{0}$ over a finite range of sensor numbers, as illustrated in Fig.~\ref{fig:3}(b). Fig.~\ref{fig:4} further compares the gains over the quadratic benchmark and the star-type network with correlated input for different link transmissivities.

\paragraph{CCR advantages with imperfect network topologies.}
Equal propagation depths are an idealization for physical cyclic networks. To study unequal depths, we write $\tau_{j}=\bar{\tau}+\epsilon_{j}$, with $\bar{\tau}=\Gamma/M$ and $\sum_{j}\epsilon_{j}=0$, and quantify the relative depth variation by $\delta_{\tau}^{2}=M^{-1}\sum_{j=1}^{M}(\epsilon_{j}/\bar{\tau})^{2}$. At fixed $M$ and $\Gamma$, the relative loss of partial QFI under small calibrated depth variations is at most $O(\delta_{\tau}^{2})$. (See Supplemental Materials for details.) Cyclic route averaging cancels the first-order change in potential information, while the loss from target--nuisance overlap is quadratic in the perturbation.

\begin{figure}[htb]
	\centering
	\includegraphics[width=\linewidth]{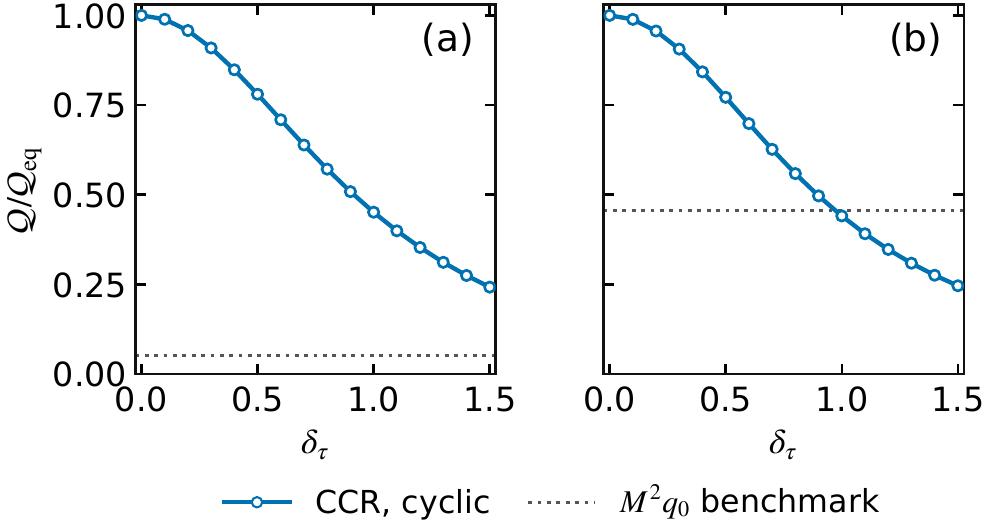}
	\caption{\label{fig:5} Accessible CCR information relative to its equal-depth value $\mathcal{Q}_{\mathrm{eq}}$, versus relative depth variation at fixed $M=\Gamma=20$. (a) Random-displacement propagation with $v=1$ and $\chi=1$. (b) Pure attenuation with $v=0.025$ and $\mathrm{e}^{-\gamma\bar{\tau}}=0.9$. Circles at nonzero grid values give averages over 1000 layouts with the specified $\delta_{\tau}$, and solid lines join them. The zero point is the equal-depth reference, and dotted lines mark $M^{2}q_{0}$.}
\end{figure}

We further examine unequal propagation depths in the two noisy examples. In units where $\bar{\tau}=1$, we fix $M=20$ and $\Gamma=20$, generate 1000 random configurations of positive depths for each prescribed $\delta_{\tau}=0.1,0.2,\dots,1.5$, and plot the sample mean of the partial QFI. Random-displacement propagation uses $v=1$ and $d=2$, giving $\chi=1$. Pure attenuation uses $v=0.025$ and $\mathrm{e}^{-\gamma\bar{\tau}}=0.9$. The point at $\delta_{\tau}=0$ is the equal-depth reference. As shown in Fig.~\ref{fig:5}, unequal depths reduce the accessible information, but CCR still outperforms the quadratic benchmark over a broad range. The End Matter gives the calculation and simulation procedure.

For $R=1$, including random-displacement propagation, CCR can be simplified to bidirectional causal routing (BCR)~\cite{xia_2026arxiv}. Since the link channels are the same in both directions, two opposite query orders give complementary preceding depths $l_{j}^{(+)}+l_{j}^{(-)}=\Gamma$ for every sensor. Their equally weighted average makes all local tangents identical and removes the dependence on individual link depths. BCR therefore retains the propagation-enhanced information for arbitrary unequal depths.

\paragraph{Discussion.} The CCR advantages can be demonstrated in optical networks. Random-displacement corresponds to beam wander in free-space optical networks~\cite{PhysRevLett.108.220501}, while pure attenuation is a common noise widely studied in current DQS protocols~\cite{Zhang_2021}. In particular, sufficient environment squeezing can extend the finite-size CCR advantage over the quadratic benchmark to probes with larger input resources. (See Supplemental Materials for details.) Optically, each link can be implemented by mixing the probe with an independent squeezed-vacuum mode on a beam splitter and discarding the environment output~\cite{RevModPhys.84.621}. Optical parametric amplification supplies the squeezed vacuum~\cite{Vahlbruch_2016_Squeezing}.

In summary, we have established how inter-node propagation and routing geometry can serve as metrological resources for DQS. Through network symmetrization, CCR converts the potential information generated by network dynamics into accessible information. At fixed input resources, CCR can achieve optimal exponential scaling of accessible information with the sensor number $M$ under unitary propagation. Even when noisy propagation degrades the input information, CCR can surpass the conventional $M^{2}$-scaling benchmark for finite sensor numbers under dissipation and retain a polynomial scaling advantage under diffusion.

\begin{acknowledgments}
	This work was supported by Guangdong Provincial Quantum Science Strategic Initiative via Project GDZX2605003, the National Natural Science Foundation of China (NSFC)/Research Grants Council (RGC) Joint Research Scheme via Project N\_HKU7107/24, the National Natural Science Foundation of China via the Excellent Young Scientists Fund (Hong Kong and Macau) Project 12322516, the Hong Kong Research Grant Council (RGC) through the General Research Fund (GRF) grant 17305625. In this work, ChatGPT (OpenAI) was used to help check analytical formulas, prepare plotting code for Figs.~\ref{fig:3}, \ref{fig:4} and S2, and prepare simulation code for Fig.~\ref{fig:5}. The authors take full responsibility for the content.
\end{acknowledgments}

\bibliography{bibliography}

\clearpage

\section*{End Matter}
\subsection*{SLD metric and target--nuisance geometry}
For a fixed network, we suppress the superscript $(\mathrm{net})$ on states. The SLDs satisfy $T_{j}=(\rho_{0}L_{j}+L_{j}\rho_{0})/2$ and define the QFIM through
\begin{equation}
	[\mathcal{Q}_{\bm{\theta}}]_{ij}
	=\frac{1}{2}\mathrm{Tr}\left[\rho_{0}\{L_{i},L_{j}\}\right]
	=\mathrm{Tr}[T_{i}L_{j}].
	\label{eq:em_qfim_sld}
\end{equation}
The Hermitian, traceless tangents span $\mathcal{T}=\mathrm{span}_{\mathbb{R}}\{T_{1},\dots,T_{M}\}$ and may be linearly dependent. Define $\mathcal{J}_{\rho_{0}}(L)=(\rho_{0}L+L\rho_{0})/2$, a positive, self-adjoint map in the Hilbert--Schmidt inner product. The SLD equation is $T_{j}=\mathcal{J}_{\rho_{0}}(L_{j})$. For $\rho_{0}=\sum_{m}p_{m}|\lambda_{m}\rangle\langle\lambda_{m}|$, its Moore--Penrose inverse acts as
\begin{equation}
	[\mathcal{J}_{\rho_{0}}^{+}(X)]_{mn}
	=\begin{cases}
		\displaystyle\frac{2X_{mn}}{p_{m}+p_{n}},&p_{m}+p_{n}>0,\\
		0,&p_{m}+p_{n}=0,
	\end{cases}
	\label{eq:em_sld_inverse}
\end{equation}
where $X_{mn}=\langle\lambda_{m}|X|\lambda_{n}\rangle$. This reduces to the ordinary inverse for full-rank states. The SLD inner product and squared norm are
\begin{align}
	\langle X,Y\rangle_{\rho_{0},\mathrm{SLD}}
	&=\sum_{m,n:p_{m}+p_{n}>0}\frac{2X_{mn}^{*}Y_{mn}}{p_{m}+p_{n}},\nonumber\\
	\left\|X\right\|_{\rho_{0},\mathrm{SLD}}^{2}
	&=\sum_{m,n:p_{m}+p_{n}>0}\frac{2|X_{mn}|^{2}}{p_{m}+p_{n}}.
	\label{eq:em_sld_metric}
\end{align}
The domain consists of Hermitian trace-class operators with $P_{\mathrm{ker}}XP_{\mathrm{ker}}=0$ and finite squared norm, where $P_{\mathrm{ker}}$ projects onto $\ker\rho_{0}$. The kernel condition follows from differentiability of the state model at an interior reference point. On this domain, Eq.~\eqref{eq:em_sld_metric} defines a real, symmetric, positive-definite inner product satisfying Cauchy--Schwarz, so subspaces of $\mathcal{T}$ admit SLD-orthogonal projections. The QFIM is its Gram matrix and has a kernel consisting of parameter directions with vanishing output tangent.

For a linear target $\xi_{\mathrm{I}}=\bm{w}^{\mathsf{T}}\bm{\theta}$ with $\bm{w}\ne\bm{0}$, choose nuisance coordinates $\bm{\xi}_{\mathrm{N}}$ so that $(\xi_{\mathrm{I}},\bm{\xi}_{\mathrm{N}})$ is an invertible reparameterization of $\bm{\theta}$. The nuisance space and a representative target tangent are
\begin{align}
	\mathcal{N}&=\left\{\sum_{j=1}^{M}a_{j}T_{j}:\bm{w}^{\mathsf{T}}\bm{a}=0\right\},\nonumber\\
	T_{\mathrm{I}}&=\sum_{j=1}^{M}u_{j}T_{j},\qquad\bm{w}^{\mathsf{T}}\bm{u}=1.
	\label{eq:em_target_nuisance}
\end{align}
Two admissible choices of $\bm{u}$ change $T_{\mathrm{I}}$ only by an element of $\mathcal{N}$, leaving its orthogonal projection unchanged. Thus, partial QFI is independent of the nuisance coordinates, while the unprojected target norm refers to a specified representative. The main-text average uses $w_{j}=1/M$ and $u_{j}=1$, with nuisance tangents $T_{\xi_{\mathrm{N},j}}=T_{j}-T_{M}$.

Minimizing the squared distance over $T_{\mathrm{N}}=\sum_{\mu}c_{\mu}T_{\xi_{\mathrm{N},\mu}}$ gives
\begin{align}
	\mathcal{Q}_{\xi_{\mathrm{I}}|\bm{\xi}_{\mathrm{N}}}
	&=\min_{T_{\mathrm{N}}\in\mathcal{N}}\left\|T_{\mathrm{I}}-T_{\mathrm{N}}\right\|_{\rho_{0},\mathrm{SLD}}^{2}\nonumber\\
	&=\left\|(\mathbb{I}-\Pi_{\mathcal{N}})T_{\mathrm{I}}\right\|_{\rho_{0},\mathrm{SLD}}^{2}\nonumber\\
	&=\mathcal{Q}_{\xi_{\mathrm{I}};\xi_{\mathrm{I}}}
	-\mathcal{Q}_{\xi_{\mathrm{I}};\bm{\xi}_{\mathrm{N}}}
	\mathcal{Q}_{\bm{\xi}_{\mathrm{N}};\bm{\xi}_{\mathrm{N}}}^{+}
	\mathcal{Q}_{\bm{\xi}_{\mathrm{N}};\xi_{\mathrm{I}}}.
	\label{eq:em_partial_information}
\end{align}
The blocks are defined in the coordinates $(\xi_{\mathrm{I}},\bm{\xi}_{\mathrm{N}})$. Their Gram structure ensures a unique minimizing nuisance tangent even for a singular nuisance block, giving the generalized Schur complement above. For positive partial QFI, measuring the SLD of the projected target locally attains the scalar QCRB~\cite{Suzuki_2020_Nuisance}. A detailed attainability proof is provided in the Supplemental Materials~\cite{Supplemental_Materials}.

\subsection*{Unitary examples attaining optimal scalings}
We use the pure Gaussian inputs specified in the main text, with fixed $v$ and $\beta$. Under unitary propagation, the input-referred sensing generators $G_{j}$ give
\begin{equation}
	[\mathcal{Q}_{\bm{\theta}}]_{ij}=4\mathrm{Re}\langle\Delta G_{i}\Delta G_{j}\rangle_{\mathrm{in}},
	\label{eq:em_generator_covariance}
\end{equation}
where $\Delta G_{j}=G_{j}-\langle G_{j}\rangle_{\mathrm{in}}$. CCR recovers the full target information, giving $\mathcal{Q}_{\bar{\theta}|\bm{\xi}_{\mathrm{N}}}^{(\mathrm{CCR})}=4\mathrm{Var}(\sum_{\ell=0}^{M-1}G_{\ell})$, where $\ell$ labels query positions along a cyclic route.

For translation propagation, $H_{P}=gP$ and $H_{S}=X^{R+1}$ with fixed $R\ge1$. Writing $\alpha=g\tau>0$, the input generators are $G_{\ell}=(X+\ell\alpha)^{R+1}$. The commutators satisfy $\mathcal{C}_{r}(\cdot)=-\mathrm{i}[K_{r},\cdot]$, with
\begin{equation}
	K_{r}=(-g)^{r}\frac{(R+1)!}{(R+1-r)!}X^{R+1-r}.
	\label{eq:em_translation_commutators}
\end{equation}
Since $K_{R+1}$ is proportional to the identity, the hierarchy terminates at $R$. The input budget is $q_{0}=4\mathrm{Var}(X^{R+1})$. Unitary propagation preserves the SLD response norms, and the fixed Gaussian position marginals give an $M$-independent growth bound $\Omega$.

The leading nonconstant term in $\sum_{\ell}G_{\ell}$ is $\alpha^{R}M^{R+1}X$, giving
\begin{align}
	\mathcal{Q}_{\bar{\theta}|\bm{\xi}_{\mathrm{N}}}^{(\mathrm{CCR})}
	&=4\mathrm{Var}\left[\sum_{\ell=0}^{M-1}(X+\ell\alpha)^{R+1}\right]\nonumber\\
	&\sim4v\alpha^{2R}M^{2R+2}.
	\label{eq:em_translation_ccr}
\end{align}
This attains the polynomial scaling in Eq.~\eqref{eq:8}. For fixed routing and $M\ge R+1$, nuisance projection instead gives $\mathcal{Q}_{\bar{\theta}|\bm{\xi}_{\mathrm{N}}}^{(\mathrm{cyc},s)}=4(R+1)!v^{R+1}M^{2}$.

For squeezing propagation, $H_{P}=\kappa(XP+PX)/2$ and $H_{S}=X$. With $\zeta=\kappa\tau>0$,
\begin{equation}
	G_{\ell}=\mathrm{e}^{\ell\zeta}X,\qquad V_{r}=(-\kappa)^{r}V_{0},\qquad q_{0}=4v.
	\label{eq:em_squeezing_responses}
\end{equation}
The nonterminating hierarchy saturates the growth constraint with $\Omega=\kappa$. Unitary propagation preserves response norms and all terms add constructively, yielding
\begin{equation}
	\mathcal{Q}_{\bar{\theta}|\bm{\xi}_{\mathrm{N}}}^{(\mathrm{CCR})}=q_{0}\left[\frac{\mathrm{e}^{M\zeta}-1}{\mathrm{e}^{\zeta}-1}\right]^{2}.
	\label{eq:em_squeezing_ccr}
\end{equation}
This saturates Eq.~\eqref{eq:9}, including its prefactor, and attains the exponential scaling $\Theta(\mathrm{e}^{2\zeta M})$. For fixed routing and $M\ge2$, unequal collinear responses make the partial QFI vanish.

For both examples, permutation-symmetric star inputs and identical branch dynamics make the target orthogonal to the nuisance space. The diagonal and off-diagonal QFIM entries $a$ and $b$ are independent of $M$, giving accessible information $Ma+M(M-1)b$. Correlated inputs have $b>0$ and attain $\Theta(M^{2})$, while product inputs have $b=0$ and attain $\Theta(M)$.

\subsection*{Imperfect network topologies}
For Fig.~\ref{fig:5}, we draw normalized gap vectors $\bm{z}\sim\mathrm{Dirichlet}(1/4,\dots,1/4)$, set $\tilde e_{j}=Mz_{j}-1$ and $\sigma_{e}^{2}=M^{-1}\sum_{j}\tilde e_{j}^{2}$, and retain draws with $\sigma_{e}\ge1.5$. The resulting $e_{j}=\tilde e_{j}/\sigma_{e}$ have zero mean and unit rms. At every grid value, we scale the same 1000 vectors using $\tau_{j}=\bar{\tau}(1+\delta_{\tau}e_{j})$, keeping all depths positive throughout $0\le\delta_{\tau}\le1.5$. These depths define the angular gaps of the circular layouts, giving 15000 unequal layouts and one equal-depth reference for both noise models. For each layout, we obtain the local Gaussian tangents from the propagated first and second moments~\cite{PhysRevA.88.040102,Safranek2019,Liu_2020}, average their SLD Gram matrices over the uniformly selected routes, and extract the partial QFI by eliminating the nuisance directions. The plotted circles are the sample means.

Let $\mathcal{Q}_{D}$ and $\mathcal{Q}_{A}$ denote the partial CCR QFIs for diffusion and attenuation, respectively. Their exact ratios to the equal-depth values at the same $M$, $\Gamma$, and input are
\begin{align}
	\frac{\mathcal{Q}_{D}}{\mathcal{Q}_{D,\mathrm{eq}}}
	&=\frac{\left[1-\frac{\chi\delta_{\tau}^{2}}{1+\chi(M-1)}\right]^{2}}{1+\delta_{\tau}^{2}}, \label{eq:em_unequal_diffusion}\\
	\frac{\mathcal{Q}_{A}}{\mathcal{Q}_{A,\mathrm{eq}}}
	&=\frac{M(\mathrm{e}^{\gamma\bar{\tau}/2}-1)^{2}}{\sum_{j}(\mathrm{e}^{\gamma\tau_{j}/2}-1)^{2}}, \label{eq:em_unequal_attenuation}
\end{align}
where $\chi=d\bar{\tau}/(2v)$. The diffusion ratio is independent of the layout at fixed $\delta_{\tau}$. For attenuation, fixing $\delta_{\tau}$ fixes the first two depth moments, while higher moments vary across layouts and enter the exponential denominator, producing a spread of simulation results around the plotted mean. For the sampled ensemble at $\delta_{\tau}=1.5$, the mean normalized QFI is $0.2462$, with a standard deviation across layouts of $0.0093$, or $3.8\%$ of the mean. Both ratios have a negative leading quadratic correction, and diffusion retains $\Theta(M^{3})$ at fixed $\chi$ for bounded $\delta_{\tau}$.

For $R=1$, BCR~\cite{xia_2026arxiv} uses complementary preceding depths $l_{j}^{(+)}=\sum_{k<j}\tau_{k}$ and $l_{j}^{(-)}=\sum_{k\ge j}\tau_{k}$. The forward route queries sensor 1 first; the reverse route queries it on returning. Both query every sensor once and traverse total depth $\Gamma$. With the same propagation channels in both directions,
\begin{equation}
	\frac{T_{j}^{(+)}+T_{j}^{(-)}}{2}
	=\mathcal{P}_{\Gamma}(V_{0})-\frac{\Gamma}{2}\mathcal{P}_{\Gamma}(V_{1}).
	\label{eq:em_bcr_complement}
\end{equation}
Discarding the direction label makes all local tangents identical, so nuisance tangents vanish. The accessible information is $M^{2}$ times the squared SLD norm of this tangent at $\rho_{0}^{(\mathrm{cyc})}$, independent of individual link depths. For random-displacement propagation, $\mathcal{Q}_{\bar{\theta}|\bm{\xi}_{\mathrm{N}}}^{(\mathrm{BCR})}=M^{2}q_{0}[1+d\Gamma/(2v)]$.

\end{document}



\title{Supplementary Materials for Exploiting Network Dynamics for Distributed Quantum Sensing via Cyclic Causal Routing}


\author{Binke Xia}
\email{binke97@hku.hk}
\affiliation{QICI Quantum Information and Computation Initiative, School of Computing and Data Science, The University of Hong Kong, Pokfulam Road, Hong Kong, China}
\author{Yuxiang Yang}
\email{yuxiang@cs.hku.hk}
\affiliation{QICI Quantum Information and Computation Initiative, School of Computing and Data Science, The University of Hong Kong, Pokfulam Road, Hong Kong, China}



\maketitle


\section{Global parameter estimation in sensing networks}
\subsection{Information metric and attainable precision bound} \label{sec:information_metric}
We use the symmetric logarithmic derivative (SLD) metric to calculate the quantum Fisher information matrix (QFIM) of sensing networks and the partial quantum Fisher information (QFI) relevant to distributed quantum sensing (DQS). Here we supplement the definitions and properties given in the End Matter and derive the attainable quantum Cram\'er--Rao bound (QCRB) for estimating a single parameter in the presence of nuisance parameters.

Consider a quantum state $\rho(\bm{\theta})$ depending on $M$ unknown parameters $\bm{\theta}=(\theta_{1},\dots,\theta_{M})^{\mathsf{T}}$. At a reference point $\bm{\theta}_{0}$, define
\begin{equation}
	\rho_{0} = \rho(\bm{\theta}_{0}),\qquad T_{j} = \left.\frac{\partial\rho(\bm{\theta})}{\partial\theta_{j}}\right|_{\bm{\theta}=\bm{\theta}_{0}},\qquad \mathcal{T} = \mathrm{span}_{\mathbb{R}}\{T_{1},\dots,T_{M}\}. \label{eq:local_tangents}
\end{equation}
The tangents are Hermitian and traceless and need not be linearly independent. In our sensing networks, the parameterized state is the network output $\rho_{\mathrm{out}}^{(\mathrm{net})}$, and we choose the weak-signal point $\bm{\theta}_{0}=\bm{0}$.

Following the End Matter, write $\mathcal{J}_{\rho_{0}}(L)=(\rho_{0}L+L\rho_{0})/2$ and choose the SLD associated with $X$ as $L_{X}=\mathcal{J}_{\rho_{0}}^{+}(X)$, so that $\mathcal{J}_{\rho_{0}}(L_{X})=X$. For $\rho_{0}=\sum_{m} p_{m}|\lambda_{m}\rangle\langle\lambda_{m}|$, its matrix elements are $(L_{X})_{mn}=2X_{mn}/(p_{m}+p_{n})$ when $p_{m}+p_{n}>0$, and zero otherwise. The SLD metric is then
\begin{equation}
	\langle X,Y\rangle_{\rho_{0},\mathrm{SLD}} = \mathrm{Tr}\bigl[X\mathcal{J}_{\rho_{0}}^{+}(Y)\bigr] = \sum_{m,n:p_{m}+p_{n} > 0}\frac{2X_{mn}^{*}Y_{mn}}{p_{m}+p_{n}}, \label{eq:sld_metric}
\end{equation}
where $X_{mn}=\langle\lambda_{m}|X|\lambda_{n}\rangle$. Its finite-norm domain consists of Hermitian trace-class operators with $P_{\mathrm{ker}}XP_{\mathrm{ker}}=0$ and $\|X\|_{\rho_{0},\mathrm{SLD}}^{2}<\infty$, where $P_{\mathrm{ker}}$ projects onto $\ker\rho_{0}$. The kernel condition makes the SLD equation solvable and follows from positivity at an interior point of a differentiable state model. The finite-norm condition is equivalent to $\mathrm{Tr}(\rho_{0}L_{X}^{2})<\infty$. For continuous-variable models, unbounded SLDs are understood on these finite-second-moment domains, and their measurements use self-adjoint realizations.

On this domain, Eq.~\eqref{eq:sld_metric} is a real, symmetric, positive-definite inner product. Its spectral form gives the Cauchy--Schwarz and triangle inequalities, and subspaces of the finite-dimensional tangent space $\mathcal{T}$ admit SLD-orthogonal projections. With $L_{j}=\mathcal{J}_{\rho_{0}}^{+}(T_{j})$, the QFIM is the Gram matrix
\begin{equation}
	[\mathcal{Q}_{\bm{\theta}}]_{ij} = \frac{1}{2}\mathrm{Tr}\bigl[\rho_{0}\{L_{i},L_{j}\}\bigr] = \mathrm{Tr}(T_{i}L_{j}) = \langle T_{i},T_{j}\rangle_{\rho_{0},\mathrm{SLD}}. \label{eq:qfim_gram}
\end{equation}
For a pure reference state $\rho_{0}=|\psi\rangle\langle\psi|$, the tangents obey $\rho_{0}T_{j}+T_{j}\rho_{0}=T_{j}$, giving $L_{j}=2T_{j}$. For unitary tangents $T_{j}=-\mathrm{i}[H_{j},\rho_{0}]$, this yields
\begin{equation}
	[\mathcal{Q}_{\bm{\theta}}]_{ij} = 4\,\mathrm{Re}\langle\Delta H_{i}\Delta H_{j}\rangle_{\psi}, \label{eq:pure_unitary_qfim}
\end{equation}
where $\Delta H_{j} = H_{j}-\langle H_{j}\rangle_{\psi}$.

To estimate a single linear target $\xi_{\mathrm{I}}=\bm{w}^{\mathsf{T}}\bm{\theta}$ with $\bm{w}\ne\bm{0}$, choose $M-1$ nuisance coordinates so that $\bm{\xi}=(\xi_{\mathrm{I}},\bm{\xi}_{\mathrm{N}}^{\mathsf{T}})^{\mathsf{T}}$ is an invertible reparameterization. The chain rule gives
\begin{equation}
	T_{\xi_{\alpha}} = \sum_{j} B_{j\alpha}T_{j},\qquad \mathcal{Q}_{\bm{\xi}} = B^{\mathsf{T}}\mathcal{Q}_{\bm{\theta}}B,\qquad B_{j\alpha} = \left.\frac{\partial\theta_{j}}{\partial\xi_{\alpha}}\right|_{\bm{\xi}^{(0)}}, \label{eq:reparameterization}
\end{equation}
where $\bm{\xi}^{(0)}=\bm{\xi}(\bm{\theta}_{0})$. As in the End Matter, the nuisance space and a representative target tangent are
\begin{equation}
	\mathcal{N} = \left\{\sum_{j} a_{j}T_{j}:\bm{w}^{\mathsf{T}}\bm{a} = 0\right\},\qquad T_{\mathrm{I}} = T_{\xi_{\mathrm{I}}} = \sum_{j} u_{j}T_{j},\qquad \bm{w}^{\mathsf{T}}\bm{u} = 1. \label{eq:target_nuisance}
\end{equation}
Nuisance variations leave the target unchanged. Two admissible target representatives differ by a nuisance tangent, so they have the same component orthogonal to $\mathcal{N}$. This efficient tangent determines the partial QFI,
\begin{equation}
	T_{\mathrm{eff}} = (\mathbb{I}-\Pi_{\mathcal{N}})T_{\mathrm{I}},\qquad \mathcal{Q}_{\xi_{\mathrm{I}}|\bm{\xi}_{\mathrm{N}}} = \|T_{\mathrm{eff}}\|_{\rho_{0},\mathrm{SLD}}^{2} = \min_{T_{\mathrm{N}} \in \mathcal{N}} \|T_{\mathrm{I}}-T_{\mathrm{N}}\|_{\rho_{0},\mathrm{SLD}}^{2}. \label{eq:partial_projection}
\end{equation}
Here $\Pi_{\mathcal{N}}$ is the SLD-orthogonal projection and $\mathbb{I}$ is the identity on the tangent space. For the average target in the Letter, take $\xi_{\mathrm{I}}=\bar{\theta}=M^{-1}\sum_{j}\theta_{j}$ and the independent deviations $\xi_{\mathrm{N},j}=\theta_{j}-\bar{\theta}$ for $j<M$. Their inverse transformation is $\theta_{j}=\xi_{\mathrm{I}}+\xi_{\mathrm{N},j}$ for $j<M$ and $\theta_{M}=\xi_{\mathrm{I}}-\sum_{j<M}\xi_{\mathrm{N},j}$, giving
\begin{equation}
	T_{\mathrm{I}} = T_{\bar{\theta}} = \sum_{j = 1}^{M}T_{j},\qquad T_{\xi_{\mathrm{N},j}} = T_{j}-T_{M},\qquad \mathcal{N} = \mathrm{span}_{\mathbb{R}}\{T_{j}-T_{M}:j < M\}. \label{eq:average_tangents}
\end{equation}

The matrix form of the partial QFI follows by writing $T_{\mathrm{N}}=\sum_{\mu} c_{\mu} T_{\xi_{\mathrm{N},\mu}}$ in Eq.~\eqref{eq:partial_projection},
\begin{align}
	\|T_{\mathrm{I}}-T_{\mathrm{N}}\|_{\rho_{0},\mathrm{SLD}}^{2} & = \mathcal{Q}_{\xi_{\mathrm{I}};\xi_{\mathrm{I}}} -2\bm{c}^{\mathsf{T}}\mathcal{Q}_{\bm{\xi}_{\mathrm{N}};\xi_{\mathrm{I}}} +\bm{c}^{\mathsf{T}}\mathcal{Q}_{\bm{\xi}_{\mathrm{N}};\bm{\xi}_{\mathrm{N}}}\bm{c}. \label{eq:projection_quadratic}
\end{align}
Minimization gives $\mathcal{Q}_{\bm{\xi}_{\mathrm{N}};\bm{\xi}_{\mathrm{N}}}\bm{c}=\mathcal{Q}_{\bm{\xi}_{\mathrm{N}};\xi_{\mathrm{I}}}$. The Gram structure puts the cross block in the range of the nuisance block, since a null vector of the latter generates a zero nuisance tangent with zero target overlap. Thus $\bm{c}=\mathcal{Q}_{\bm{\xi}_{\mathrm{N}};\bm{\xi}_{\mathrm{N}}}^{+}\mathcal{Q}_{\bm{\xi}_{\mathrm{N}};\xi_{\mathrm{I}}}$ is a minimizer even for a singular nuisance block. Substitution yields the generalized Schur complement
\begin{equation}
	\mathcal{Q}_{\xi_{\mathrm{I}}|\bm{\xi}_{\mathrm{N}}} = \mathcal{Q}_{\xi_{\mathrm{I}};\xi_{\mathrm{I}}} -\mathcal{Q}_{\xi_{\mathrm{I}};\bm{\xi}_{\mathrm{N}}} \mathcal{Q}_{\bm{\xi}_{\mathrm{N}};\bm{\xi}_{\mathrm{N}}}^{+} \mathcal{Q}_{\bm{\xi}_{\mathrm{N}};\xi_{\mathrm{I}}}. \label{eq:partial_schur}
\end{equation}
The differences $T_{\mathrm{I}}-T_{\mathrm{N}}$ cover all output responses to parameter variations with unit target response, giving the equivalent form
\begin{equation}
	\mathcal{Q}_{\xi_{\mathrm{I}}|\bm{\xi}_{\mathrm{N}}} = \min_{\bm{a}:\bm{w}^{\mathsf{T}}\bm{a} = 1} \bm{a}^{\mathsf{T}}\mathcal{Q}_{\bm{\theta}}\bm{a}. \label{eq:constrained_information}
\end{equation}

To obtain the precision bound, consider a positive operator-valued measure (POVM) $\{E_{x}\}$ with probabilities $p(x|\bm{\xi})=\mathrm{Tr}[\rho(\bm{\xi})E_{x}]$ and a scalar estimator $\hat{\xi}_{\mathrm{I}}(x)$. Local unbiasedness at $\bm{\xi}^{(0)}$ requires
\begin{equation}
	\mathbb{E}_{0}[\hat{\xi}_{\mathrm{I}}] = \xi_{\mathrm{I}}^{(0)},\qquad \left.\partial_{\xi_{\mathrm{I}}}\mathbb{E}_{\bm{\xi}}[\hat{\xi}_{\mathrm{I}}]\right|_{\bm{\xi}^{(0)}} = 1,\qquad \left.\partial_{\xi_{\mathrm{N},\mu}}\mathbb{E}_{\bm{\xi}}[\hat{\xi}_{\mathrm{I}}]\right|_{\bm{\xi}^{(0)}} = 0. \label{eq:local_unbiasedness}
\end{equation}
The subscript $0$ denotes evaluation at the reference point. We use finite-second-moment estimators for which differentiation can be interchanged with the outcome sum or integral. With $a_{x}=\hat{\xi}_{\mathrm{I}}(x)-\xi_{\mathrm{I}}^{(0)}$ and $X=\sum_{x} a_{x}E_{x}$, these conditions become
\begin{equation}
	\mathrm{Tr}(\rho_{0}X) = 0,\qquad \mathrm{Tr}(T_{\mathrm{I}}X) = 1,\qquad \mathrm{Tr}(T_{\mathrm{N}}X) = 0\quad(T_{\mathrm{N}} \in \mathcal{N}). \label{eq:operator_unbiasedness}
\end{equation}
The POVM moment inequality $\mathrm{Var}_{0}(\hat{\xi}_{\mathrm{I}})\ge\mathrm{Tr}(\rho_{0}X^{2})$ follows from
\begin{equation}
	\sum_{x} a_{x}^{2}E_{x}-X^{2} = \sum_{x}(a_{x} I-X)E_{x}(a_{x} I-X) \succeq 0. \label{eq:povm_moment}
\end{equation}
Let $L_{\mathrm{eff}}=\mathcal{J}_{\rho_{0}}^{+}(T_{\mathrm{eff}})$. Equation~\eqref{eq:operator_unbiasedness} gives $\mathrm{Tr}(T_{\mathrm{eff}}X)=1$, and the state-weighted Cauchy--Schwarz inequality yields
\begin{equation}
	1 = \left[\frac{1}{2}\mathrm{Tr}\bigl(\rho_{0}\{L_{\mathrm{eff}},X\}\bigr)\right]^{2} \le \mathrm{Tr}(\rho_{0}L_{\mathrm{eff}}^{2})\,\mathrm{Tr}(\rho_{0}X^{2}) \le \mathcal{Q}_{\xi_{\mathrm{I}}|\bm{\xi}_{\mathrm{N}}} \,\mathrm{Var}_{0}(\hat{\xi}_{\mathrm{I}}). \label{eq:scalar_bound_proof}
\end{equation}
For positive partial QFI, the one-copy variance is therefore bounded below by $\mathcal{Q}_{\xi_{\mathrm{I}}|\bm{\xi}_{\mathrm{N}}}^{-1}$. If the partial QFI vanishes, $T_{\mathrm{I}}\in\mathcal{N}$, making the unit target response and zero nuisance response incompatible.

The bound is attained by measuring the efficient SLD. The SLD equation and nuisance orthogonality give
\begin{align}
	\mathrm{Tr}(\rho_{0}L_{\mathrm{eff}}) & = 0,\qquad \mathrm{Tr}(\rho_{0}L_{\mathrm{eff}}^{2}) = \mathcal{Q}_{\xi_{\mathrm{I}}|\bm{\xi}_{\mathrm{N}}}, \nonumber\\
	\mathrm{Tr}(T_{\mathrm{I}}L_{\mathrm{eff}}) & = \mathcal{Q}_{\xi_{\mathrm{I}}|\bm{\xi}_{\mathrm{N}}},\qquad \mathrm{Tr}(T_{\mathrm{N}}L_{\mathrm{eff}}) = 0\quad(T_{\mathrm{N}} \in \mathcal{N}). \label{eq:efficient_sld_properties}
\end{align}
Thus, assigning its spectral outcome $\lambda$ the estimate
\begin{equation}
	\hat{\xi}_{\mathrm{I}}(\lambda) = \xi_{\mathrm{I}}^{(0)} +\frac{\lambda}{\mathcal{Q}_{\xi_{\mathrm{I}}|\bm{\xi}_{\mathrm{N}}}} \quad\text{gives}\quad \mathrm{Var}_{0}(\hat{\xi}_{\mathrm{I}}) = \frac{1}{\mathcal{Q}_{\xi_{\mathrm{I}}|\bm{\xi}_{\mathrm{N}}}}. \label{eq:efficient_estimator}
\end{equation}
This estimator satisfies Eq.~\eqref{eq:local_unbiasedness}. Independent repetitions multiply the QFIM and partial QFI by $\nu$. Thus, for any measurement on the $\nu$ outputs,
\begin{equation}
	\mathrm{Var}_{0}(\hat{\xi}_{\mathrm{I}}) \ge \frac{1}{\nu\mathcal{Q}_{\xi_{\mathrm{I}}|\bm{\xi}_{\mathrm{N}}}}, \label{eq:scalar_qcrb}
\end{equation}
and averaging independent estimates from Eq.~\eqref{eq:efficient_estimator} attains the bound. The efficient SLD is set at the reference point, including its nuisance coordinates, establishing pointwise local attainability. In regular identifiable models, preliminary localization followed by adaptive efficient-SLD measurements gives the corresponding asymptotic precision.

A parameter-independent completely positive trace-preserving (CPTP) map $\mathcal{P}$ contracts the SLD norm,
\begin{equation}
	\|\mathcal{P}(X)\|_{\mathcal{P}(\rho),\mathrm{SLD}}^{2} \le \|X\|_{\rho,\mathrm{SLD}}^{2}. \label{eq:sld_monotonicity}
\end{equation}
Both the reference state and the tangent are mapped by the same channel. To prove this, use the variational representation
\begin{equation}
	\|X\|_{\rho,\mathrm{SLD}}^{2} = \sup_{L = L^{\dagger}}\left\{2\mathrm{Tr}(XL)-\mathrm{Tr}(\rho L^{2})\right\}, \label{eq:sld_variational}
\end{equation}
where the supremum is over bounded Hermitian test operators. In the eigenbasis of $\rho$, completing the square gives
\begin{equation}
	2\mathrm{Tr}(XL)-\mathrm{Tr}(\rho L^{2}) = \|X\|_{\rho,\mathrm{SLD}}^{2}-\frac{1}{2}\sum_{\substack{m,n \\ p_{m}+p_{n} > 0}}(p_{m}+p_{n}) \left|L_{mn}-\frac{2X_{mn}}{p_{m}+p_{n}}\right|^{2}. \label{eq:variational_square}
\end{equation}
In finite dimension, $L=\mathcal{J}_{\rho}^{+}(X)$ reaches the upper bound. In a separable infinite-dimensional space, its finite-rank spectral compressions approach the same bound. A nonzero kernel--kernel block or a divergent SLD spectral sum makes the supremum infinite, so its finiteness also characterizes the SLD domain.

The trace adjoint $\mathcal{P}^{\dagger}$ is unital and completely positive, implying $\mathcal{P}^{\dagger}(L^{2})\succeq[\mathcal{P}^{\dagger}(L)]^{2}$. This follows by applying $\mathcal{P}^{\dagger}$ to each block of the positive matrix $\left(\begin{smallmatrix}L^{2}&L\\L&I\end{smallmatrix}\right)$ and taking its Schur complement. With $\sigma=\mathcal{P}(\rho)$, we obtain
\begin{align}
	& \sup_{L = L^{\dagger}}\left\{2\mathrm{Tr}[\mathcal{P}(X)L]-\mathrm{Tr}(\sigma L^{2})\right\} \nonumber\\
	& \quad = \sup_{L = L^{\dagger}}\left\{2\mathrm{Tr}[X\mathcal{P}^{\dagger}(L)] -\mathrm{Tr}[\rho\mathcal{P}^{\dagger}(L^{2})]\right\} \nonumber\\
	& \quad \le \sup_{L = L^{\dagger}}\left\{2\mathrm{Tr}[X\mathcal{P}^{\dagger}(L)] -\mathrm{Tr}\bigl[\rho(\mathcal{P}^{\dagger}(L))^{2}\bigr]\right\} \nonumber\\
	& \quad \le \sup_{K = K^{\dagger}}\left\{2\mathrm{Tr}(XK)-\mathrm{Tr}(\rho K^{2})\right\} = \|X\|_{\rho,\mathrm{SLD}}^{2}. \label{eq:monotonicity_proof}
\end{align}
The last inequality extends the supremum to all bounded Hermitian input operators. Its finite upper bound places $\mathcal{P}(X)$ in the SLD domain at $\sigma$, so the first supremum is its squared SLD norm. This proves Eq.~\eqref{eq:sld_monotonicity}.

For a unitary channel $\mathcal{P}(X)=UXU^{\dagger}$, the adjoint obeys $\mathcal{P}^{\dagger}(L^{2})=[\mathcal{P}^{\dagger}(L)]^{2}$, and $K=U^{\dagger}LU$ runs through all bounded Hermitian input operators. Both inequalities in Eq.~\eqref{eq:monotonicity_proof} are then equalities, giving
\begin{equation}
	\|UXU^{\dagger}\|_{U\rho U^{\dagger},\mathrm{SLD}}^{2} = \|X\|_{\rho,\mathrm{SLD}}^{2}. \label{eq:unitary_isometry}
\end{equation}

\subsection{Network responses and information bound} \label{sec:network_responses}
\begin{figure}[htb]
	\centering
	\includegraphics[width=0.5\linewidth]{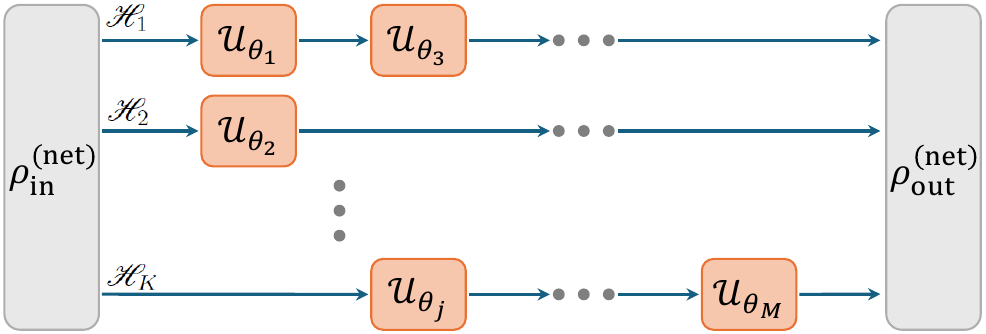}
	\caption{\label{fig:general_network} General sensing network with $M$ sensors and $K$ probe subsystems. Horizontal lines represent the probe Hilbert spaces $\mathscr{H}_{a}$. Orange boxes represent sensing channels $\mathcal{U}_{\theta_{j}}$, and the connecting links implement parameter-independent propagation. A probe can query several sensors sequentially, while different probes can query in parallel. The joint input may be correlated.}
\end{figure}

We consider the general sensing network of the Letter, illustrated in Figure ~\ref{fig:general_network}. Each of its $M$ sensors is queried once per trial by one of $K$ probe subsystems, with $1\le K\le M$. The joint input $\rho_{\mathrm{in}}^{(\mathrm{net})}$ is defined on $\mathscr{H}_{\mathrm{net}}=\bigotimes_{a=1}^{K}\mathscr{H}_{a}$, where $\mathscr{H}_{a}\simeq\mathscr{H}$, and may contain correlations among the probes. A fixed routing configuration specifies the probe $a(j)$ that queries sensor $j$ and a permutation $\pi$ consistent with the query order along each probe's route. As in the Letter, a local superoperator $\mathcal{A}^{(j)}=\mathcal{A}^{[a(j)]}$ acts on factor $a(j)$ and as the identity on all other factors.

Local sensing is generated by $\mathcal{H}_{S}(\cdot)=-\mathrm{i}[H_{S},\cdot]$, with $\mathcal{U}_{\theta}=\mathrm{e}^{\theta\mathcal{H}_{S}}$. Each link implements the dynamical semigroup $\mathcal{P}_{\tau}=\mathrm{e}^{\tau\mathcal{L}_{P}}$ generated by the same local Lindblad generator $\mathcal{L}_{P}$. If $\tau_{m,a}\ge0$ is the depth traversed by probe $a$ in propagation interval $m$, the global propagation in that interval is $\mathcal{P}_{m}^{(\mathrm{net})}=\bigotimes_{a=1}^{K}\mathcal{P}_{\tau_{m,a}}$, with $\tau_{m,a}=0$ on an idle factor. The output $\rho_{\mathrm{out}}^{(\mathrm{net})}=\Phi_{\bm{\theta}}^{(\mathrm{net})}(\rho_{\mathrm{in}}^{(\mathrm{net})})$ is therefore described by
\begin{equation}
	\Phi_{\bm{\theta}}^{(\mathrm{net})} = \mathcal{P}_{M}^{(\mathrm{net})}\circ\mathcal{U}_{\theta_{\pi(M)}}^{(\pi(M))}\circ\mathcal{P}_{M-1}^{(\mathrm{net})}\circ\cdots\circ\mathcal{U}_{\theta_{\pi(1)}}^{(\pi(1))}\circ\mathcal{P}_{0}^{(\mathrm{net})}. \label{eq:general_network_channel}
\end{equation}
Channel composition acts from right to left. The intervals $m=0$ and $m=M$ include propagation before the first and after the last query. Operations on distinct probe factors commute, so the representation also includes parallel queries. Any ordering that preserves each probe's local sequence of sensing and propagation gives the same network channel, including for correlated inputs.

At the weak-signal point $\bm{\theta}=\bm{0}$, every sensing channel becomes the identity. The reference propagation and state are
\begin{equation}
	\mathcal{P}^{(\mathrm{net})} = \mathcal{P}_{M}^{(\mathrm{net})}\circ\cdots\circ\mathcal{P}_{0}^{(\mathrm{net})},\qquad \rho_{0}^{(\mathrm{net})} = \mathcal{P}^{(\mathrm{net})}(\rho_{\mathrm{in}}^{(\mathrm{net})}). \label{eq:network_reference_propagation}
\end{equation}
All output SLD norms below are evaluated at this reference state. We use the average target $\bar{\theta}=M^{-1}\sum_{j=1}^{M}\theta_{j}$, whose common-shift tangent is $T_{\bar{\theta}}=\sum_{j=1}^{M}T_{j}$ as in Eq.~\eqref{eq:average_tangents}.

To obtain the bare-sensing benchmark, set every propagation channel in Eq.~\eqref{eq:general_network_channel} to the identity. The reference state is then $\rho_{\mathrm{in}}^{(\mathrm{net})}$, and differentiating the sensing channel at $\bm{\theta}=\bm{0}$ gives
\begin{equation}
	T_{j}^{(\mathrm{bare})} = \mathcal{H}_{S}^{(j)}(\rho_{\mathrm{in}}^{(\mathrm{net})}),\qquad T_{\bar{\theta}}^{(\mathrm{bare})} = \sum_{j = 1}^{M}\mathcal{H}_{S}^{(j)}(\rho_{\mathrm{in}}^{(\mathrm{net})}). \label{eq:bare_network_tangents}
\end{equation}
The input-resource constraint in Eq.~(2) of the Letter imposes the same $M$-independent budget on each sensing interaction,
\begin{equation}
	\left\|\mathcal{H}_{S}^{(j)}(\rho_{\mathrm{in}}^{(\mathrm{net})})\right\|_{\rho_{\mathrm{in}}^{(\mathrm{net})},\mathrm{SLD}}^{2} \le q_{0},\qquad j = 1,\dots,M. \label{eq:bare_input_budget}
\end{equation}
The norm is taken on the full joint input, so the budget includes information supported by correlations among the probes. Since the nuisance projection cannot increase the target norm, the triangle inequality yields
\begin{equation}
	\mathcal{Q}_{\bar{\theta}|\bm{\xi}_{\mathrm{N}}}^{(\mathrm{bare})} \le \mathcal{Q}_{\bar{\theta};\bar{\theta}}^{(\mathrm{bare})} = \left\|\sum_{j = 1}^{M}T_{j}^{(\mathrm{bare})}\right\|_{\rho_{\mathrm{in}}^{(\mathrm{net})},\mathrm{SLD}}^{2} \le \left[\sum_{j = 1}^{M}\left\|T_{j}^{(\mathrm{bare})}\right\|_{\rho_{\mathrm{in}}^{(\mathrm{net})},\mathrm{SLD}}\right]^{2} \le M^{2}q_{0}. \label{eq:bare_information_bound}
\end{equation}
If all bare-sensing tangents are identical and have squared norm $q_{0}$, their nuisance differences vanish and both the pure QFI and the partial QFI attain $M^{2}q_{0}$.

We now restore propagation. For sensor $j=\pi(m)$, let $\mathcal{P}_{<j}^{(\mathrm{net})}=\mathcal{P}_{m-1}^{(\mathrm{net})}\cdots\mathcal{P}_{0}^{(\mathrm{net})}$ and $\mathcal{P}_{>j}^{(\mathrm{net})}=\mathcal{P}_{M}^{(\mathrm{net})}\cdots\mathcal{P}_{m}^{(\mathrm{net})}$. Direct differentiation of Eq.~\eqref{eq:general_network_channel} gives
\begin{equation}
	T_{j} = \mathcal{P}_{>j}^{(\mathrm{net})}\mathcal{H}_{S}^{(j)}\mathcal{P}_{<j}^{(\mathrm{net})}(\rho_{\mathrm{in}}^{(\mathrm{net})}),\qquad l_{j} = \sum_{n = 0}^{m-1}\tau_{n,a(j)}. \label{eq:network_query_tangent}
\end{equation}
Here $l_{j}$ is the depth accumulated by the querying probe before reaching sensor $j$, including any initial propagation. Propagation on the other factors commutes with $\mathcal{H}_{S}^{(j)}$, while the semigroup property combines the preceding propagation on factor $a(j)$ into $\mathcal{P}_{l_{j}}$.

Following Eq.~(3) of the Letter, define the nested commutators and their input responses by
\begin{equation}
	\mathcal{C}_{0} = \mathcal{H}_{S},\qquad \mathcal{C}_{r+1} = [\mathcal{L}_{P},\mathcal{C}_{r}],\qquad V_{r}^{(j)} = \mathcal{C}_{r}^{(j)}(\rho_{\mathrm{in}}^{(\mathrm{net})}). \label{eq:network_commutator_responses}
\end{equation}
The hierarchy has depth $R$ if $\mathcal{C}_{R}\ne0$ and $\mathcal{C}_{R+1}=0$, and $R=\infty$ if it does not terminate. The Baker--Campbell--Hausdorff conjugation formula~\cite{Wilcox_1967} gives
\begin{equation}
	\mathrm{e}^{-l\mathcal{L}_{P}}\mathcal{H}_{S}\mathrm{e}^{l\mathcal{L}_{P}} = \mathrm{e}^{-l\,\mathrm{ad}_{\mathcal{L}_{P}}}(\mathcal{H}_{S}) = \sum_{r = 0}^{R}\frac{(-l)^{r}}{r!}\mathcal{C}_{r}. \label{eq:sensing_conjugation}
\end{equation}
The conjugation is understood algebraically on the common response domain. Multiplying Eq.~\eqref{eq:sensing_conjugation} from the left by $\mathrm{e}^{l\mathcal{L}_{P}}=\mathcal{P}_{l}$ yields
\begin{equation}
	\mathcal{H}_{S}\mathcal{P}_{l} = \mathcal{P}_{l}\sum_{r = 0}^{R}\frac{(-l)^{r}}{r!}\mathcal{C}_{r}. \label{eq:forward_commutator_expansion}
\end{equation}
The sum terminates exactly for finite $R$ and is taken on its convergence domain for $R=\infty$.

Applying Eq.~\eqref{eq:forward_commutator_expansion} on factor $a(j)$ and combining all propagation factors gives
\begin{equation}
	T_{j} = \sum_{r = 0}^{R}\frac{(-l_{j})^{r}}{r!}\mathcal{P}^{(\mathrm{net})}\left(V_{r}^{(j)}\right), \label{eq:network_input_tangents}
\end{equation}
which is Eq.~(4) of the Letter. Successive commutators describe how propagation changes the sensing response. Their coefficients depend on the propagation history before the query, whereas every response is carried to readout by the same total network channel $\mathcal{P}^{(\mathrm{net})}$. The depths $l_{j}$ thus encode how routing geometry weights the dynamical responses.

To bound these responses, we impose the commutator-growth constraint in Eq.~(5) of the Letter,
\begin{equation}
	\left\|\mathcal{P}^{(\mathrm{net})}\left(V_{r+1}^{(j)}\right)\right\|_{\rho_{0}^{(\mathrm{net})},\mathrm{SLD}} \le \Omega\left\|\mathcal{P}^{(\mathrm{net})}\left(V_{r}^{(j)}\right)\right\|_{\rho_{0}^{(\mathrm{net})},\mathrm{SLD}}. \label{eq:network_response_growth}
\end{equation}
The constant $\Omega\ge0$ has units of inverse depth and is independent of $M$, $r$, and $j$. This constraint fixes the local rate of conversion between successive responses after their common propagation. Holding $\Omega$ fixed separates this local response scale from the enhancement supplied by the accumulated depths.

Applying SLD monotonicity, Eq.~\eqref{eq:sld_monotonicity}, to the bare-sensing response $V_{0}^{(j)}=\mathcal{H}_{S}^{(j)}(\rho_{\mathrm{in}}^{(\mathrm{net})})$ transfers the input budget to the output,
\begin{equation}
	\left\|\mathcal{P}^{(\mathrm{net})}\left(V_{0}^{(j)}\right)\right\|_{\rho_{0}^{(\mathrm{net})},\mathrm{SLD}}^{2} \le \left\|V_{0}^{(j)}\right\|_{\rho_{\mathrm{in}}^{(\mathrm{net})},\mathrm{SLD}}^{2} \le q_{0}. \label{eq:bare_response_contraction}
\end{equation}
Iterating Eq.~\eqref{eq:network_response_growth} then bounds every propagated response,
\begin{equation}
	\left\|\mathcal{P}^{(\mathrm{net})}\left(V_{r}^{(j)}\right)\right\|_{\rho_{0}^{(\mathrm{net})},\mathrm{SLD}} \le \Omega^{r}\left\|\mathcal{P}^{(\mathrm{net})}\left(V_{0}^{(j)}\right)\right\|_{\rho_{0}^{(\mathrm{net})},\mathrm{SLD}}. \label{eq:propagated_response_bound}
\end{equation}
The triangle inequality applied to Eq.~\eqref{eq:network_input_tangents} yields
\begin{equation}
	\|T_{j}\|_{\rho_{0}^{(\mathrm{net})},\mathrm{SLD}} \le \sum_{r = 0}^{R}\frac{l_{j}^{r}}{r!}\left\|\mathcal{P}^{(\mathrm{net})}\left(V_{r}^{(j)}\right)\right\|_{\rho_{0}^{(\mathrm{net})},\mathrm{SLD}} \le \left[\sum_{r = 0}^{R}\frac{(\Omega l_{j})^{r}}{r!}\right]\left\|\mathcal{P}^{(\mathrm{net})}\left(V_{0}^{(j)}\right)\right\|_{\rho_{0}^{(\mathrm{net})},\mathrm{SLD}}. \label{eq:network_local_information_bound}
\end{equation}
For a nonterminating hierarchy, Eqs.~\eqref{eq:bare_response_contraction} and~\eqref{eq:propagated_response_bound} bound the sum of the SLD norms by $\sqrt{q_{0}}\,\mathrm{e}^{\Omega l_{j}}$, ensuring absolute convergence of the propagated response series at every finite depth.

The route-depth moments collect the contributions from all queries,
\begin{equation}
	u_{0} = M,\qquad u_{r} = \sum_{j = 1}^{M}l_{j}^{r}\quad(r \ge 1). \label{eq:network_route_moments}
\end{equation}
A second application of the triangle inequality, followed by Eq.~\eqref{eq:bare_response_contraction}, gives
\begin{align}
	\|T_{\bar{\theta}}\|_{\rho_{0}^{(\mathrm{net})},\mathrm{SLD}} & \le \sum_{j = 1}^{M}\|T_{j}\|_{\rho_{0}^{(\mathrm{net})},\mathrm{SLD}} \nonumber\\
	& \le \sum_{j = 1}^{M}\left[\sum_{r = 0}^{R}\frac{(\Omega l_{j})^{r}}{r!}\right]\left\|\mathcal{P}^{(\mathrm{net})}\left(V_{0}^{(j)}\right)\right\|_{\rho_{0}^{(\mathrm{net})},\mathrm{SLD}} \nonumber\\
	& \le \sqrt{q_{0}}\sum_{r = 0}^{R}\frac{\Omega^{r}u_{r}}{r!}. \label{eq:network_target_norm_bound}
\end{align}
Squaring and using Eq.~\eqref{eq:partial_projection}, we obtain the uniform information bound under the input budget,
\begin{equation}
	\mathcal{Q}_{\bar{\theta}|\bm{\xi}_{\mathrm{N}}} \le \mathcal{Q}_{\bar{\theta};\bar{\theta}} \le q_{0}\left[\sum_{r = 0}^{R}\frac{\Omega^{r}u_{r}}{r!}\right]^{2}. \label{eq:network_information_bound}
\end{equation}
When $R=\infty$, summing the series at each query depth gives
\begin{equation}
	\mathcal{Q}_{\bar{\theta}|\bm{\xi}_{\mathrm{N}}} \le \mathcal{Q}_{\bar{\theta};\bar{\theta}} \le q_{0}\left[\sum_{j = 1}^{M}\mathrm{e}^{\Omega l_{j}}\right]^{2}. \label{eq:network_exponential_bound}
\end{equation}

These bounds separate two competing effects of network propagation on DQS. The accumulated propagation depths weight successive commutator responses and enter the collective information bound through the route-depth moments $u_{r}$. At fixed $\Omega$, the resulting enhancement comes entirely from inter-node propagation and routing geometry. Squaring Eq.~\eqref{eq:network_local_information_bound} bounds each query's information by the product of a depth-dependent enhancement factor and the bare-sensing information retained after total network propagation, $\|\mathcal{P}^{(\mathrm{net})}(V_{0}^{(j)})\|_{\rho_{0}^{(\mathrm{net})},\mathrm{SLD}}^{2}$. Equation~\eqref{eq:network_target_norm_bound} combines these contributions across the network. SLD monotonicity governs the contraction of this input information, while unitary propagation preserves it exactly by Eq.~\eqref{eq:unitary_isometry}. Even in a noisy network, the accumulated response enhancement can outweigh this contraction and yield a net metrological gain.

\section{Metrological information in star-type and cyclic sensing networks} \label{sec:star_cyclic_information}

\subsection{Star-type network} \label{sec:star_network}
In a star-type sensing network, the hub distributes one probe subsystem to each sensor. Each branch undergoes propagation before its sensing query, giving
\begin{equation}
	\Phi_{\bm{\theta}}^{(\mathrm{star})} = \bigotimes_{j = 1}^{M}\left(\mathcal{U}_{\theta_{j}}\circ\mathcal{P}_{\tau_{j}}\right) = \mathcal{U}_{\bm{\theta}}^{(\mathrm{star})}\circ\mathcal{P}_{\bm{\tau}}^{(\mathrm{star})}, \label{eq:star_network_channel}
\end{equation}
where $\mathcal{U}_{\bm{\theta}}^{(\mathrm{star})}=\bigotimes_{j=1}^{M}\mathcal{U}_{\theta_{j}}$ and $\mathcal{P}_{\bm{\tau}}^{(\mathrm{star})}=\bigotimes_{j=1}^{M}\mathcal{P}_{\tau_{j}}$. In the general representation of Eq.~\eqref{eq:general_network_channel}, this corresponds to $K=M$, $a(j)=j$, $\mathcal{P}_{0}^{(\mathrm{star})}=\mathcal{P}_{\bm{\tau}}^{(\mathrm{star})}$, and identity propagation in all subsequent intervals. Thus the depth preceding query $j$ is $l_{j}=\tau_{j}$, and the reference state is $\rho_{0}^{(\mathrm{star})}=\mathcal{P}_{\bm{\tau}}^{(\mathrm{star})}(\rho_{\mathrm{in}}^{(\mathrm{star})})$.

Differentiation at $\bm{\theta}=\bm{0}$ and Eq.~\eqref{eq:network_input_tangents} give
\begin{equation}
	T_{j}^{(\mathrm{star})} = \mathcal{H}_{S}^{(j)}(\rho_{0}^{(\mathrm{star})}) = \sum_{r = 0}^{R}\frac{(-\tau_{j})^{r}}{r!}\mathcal{P}_{\bm{\tau}}^{(\mathrm{star})}\left(V_{r}^{(j)}\right), \label{eq:star_local_tangents}
\end{equation}
where $V_{r}^{(j)}=\mathcal{C}_{r}^{(j)}(\rho_{\mathrm{in}}^{(\mathrm{star})})$. Write $\upsilon^{(j)}=\|T_{j}^{(\mathrm{star})}\|_{\rho_{0}^{(\mathrm{star})},\mathrm{SLD}}^{2}$ for the local information. Applying Eqs.~\eqref{eq:network_local_information_bound} and~\eqref{eq:bare_response_contraction} yields
\begin{equation}
	\upsilon^{(j)} \le \left\|\mathcal{P}_{\bm{\tau}}^{(\mathrm{star})}\left(V_{0}^{(j)}\right)\right\|_{\rho_{0}^{(\mathrm{star})},\mathrm{SLD}}^{2}\left[\sum_{r = 0}^{R}\frac{(\Omega\tau_{j})^{r}}{r!}\right]^{2} \le q_{0}\left[\sum_{r = 0}^{R}\frac{(\Omega\tau_{j})^{r}}{r!}\right]^{2}. \label{eq:star_local_information_bound}
\end{equation}
The common-shift tangent is $T_{\bar{\theta}}^{(\mathrm{star})}=\sum_{j=1}^{M}T_{j}^{(\mathrm{star})}$. Nuisance projection and the triangle inequality therefore give
\begin{equation}
	\mathcal{Q}_{\bar{\theta}|\bm{\xi}_{\mathrm{N}}}^{(\mathrm{star})} \le \mathcal{Q}_{\bar{\theta};\bar{\theta}}^{(\mathrm{star})} \le \left[\sum_{j = 1}^{M}\sqrt{\upsilon^{(j)}}\right]^{2} \le q_{0}\left[\sum_{j = 1}^{M}\sum_{r = 0}^{R}\frac{(\Omega\tau_{j})^{r}}{r!}\right]^{2}. \label{eq:star_information_bound}
\end{equation}
For equal branch depths $\tau_{j}=\tau$, this reduces to Eq.~(6) of the Letter,
\begin{equation}
	\mathcal{Q}_{\bar{\theta}|\bm{\xi}_{\mathrm{N}}}^{(\mathrm{star})} \le \mathcal{Q}_{\bar{\theta};\bar{\theta}}^{(\mathrm{star})} \le M^{2}q_{0}\left[\sum_{r = 0}^{R}\frac{(\Omega\tau)^{r}}{r!}\right]^{2}. \label{eq:star_equal_depth_bound}
\end{equation}
At fixed $\tau$, propagation contributes a prefactor controlled by the depth of an individual branch. For $R=\infty$, the upper bound becomes $M^{2}q_{0}\mathrm{e}^{2\Omega\tau}$.

The optimal configuration that saturates the target-information triangle bound and retains the full information about the average has equal local tangents,
\begin{equation}
	T_{j}^{(\mathrm{star})} = T_{k}^{(\mathrm{star})}\quad\text{for all }j,k. \label{eq:star_optimal_tangents}
\end{equation}
All local information values then equal $\upsilon$, the nuisance differences vanish, and $T_{\bar{\theta}}^{(\mathrm{star})}=MT_{j}^{(\mathrm{star})}$. Consequently,
\begin{equation}
	\mathcal{N}^{(\mathrm{star})} = \{0\},\qquad \mathcal{Q}_{\bar{\theta}|\bm{\xi}_{\mathrm{N}}}^{(\mathrm{star,opt})} = \mathcal{Q}_{\bar{\theta};\bar{\theta}}^{(\mathrm{star,opt})} = M^{2}\upsilon. \label{eq:star_optimal_information}
\end{equation}
Equal branch depths and suitable input correlations can make the local sensing operations produce the same joint response. For a nonzero, size-independent local information $\upsilon$, Eq.~\eqref{eq:star_optimal_information} gives quadratic information scaling. The value of $\upsilon$ remains bounded by Eq.~\eqref{eq:star_local_information_bound}.

For product inputs, independent propagation instead preserves the factorization
\begin{equation}
	\rho_{\mathrm{in}}^{(\mathrm{star})} = \bigotimes_{j = 1}^{M}\rho_{\mathrm{in}}^{(j)},\qquad \rho_{0}^{(\mathrm{star})} = \bigotimes_{j = 1}^{M}\rho_{0}^{(j)},\qquad \rho_{0}^{(j)} = \mathcal{P}_{\tau_{j}}(\rho_{\mathrm{in}}^{(j)}). \label{eq:star_product_reference}
\end{equation}
An SLD for $T_{j}^{(\mathrm{star})}$ can be chosen to act only on factor $j$, with zero expectation. For distinct factors, the SLD overlap factorizes into the product of these zero expectations. Thus the local tangents are SLD-orthogonal and the QFIM is diagonal,
\begin{equation}
	\left[\mathcal{Q}_{\bm{\theta}}^{(\mathrm{star,prod})}\right]_{jk} = \left\langle T_{j}^{(\mathrm{star})},T_{k}^{(\mathrm{star})}\right\rangle_{\rho_{0}^{(\mathrm{star})},\mathrm{SLD}} = \delta_{jk}\upsilon^{(j)}. \label{eq:star_product_qfim}
\end{equation}
The pure QFI is therefore $\mathcal{Q}_{\bar{\theta};\bar{\theta}}^{(\mathrm{star,prod})}=\sum_{j=1}^{M}\upsilon^{(j)}$. For the partial QFI, the constrained form in Eq.~\eqref{eq:constrained_information}, with $w_{j}=1/M$, gives
\begin{equation}
	\mathcal{Q}_{\bar{\theta}|\bm{\xi}_{\mathrm{N}}}^{(\mathrm{star,prod})} = \min_{\sum_{j}a_{j} = M}\sum_{j = 1}^{M}\upsilon^{(j)}a_{j}^{2}. \label{eq:star_product_minimization}
\end{equation}
For positive branch information, the Cauchy--Schwarz inequality gives $M^{2}=(\sum_{j}a_{j})^{2}\le(\sum_{j}\upsilon^{(j)}a_{j}^{2})(\sum_{j}[\upsilon^{(j)}]^{-1})$. Equality is attained by $a_{j}=M[\upsilon^{(j)}]^{-1}/\sum_{k}[\upsilon^{(k)}]^{-1}$, yielding
\begin{equation}
	\mathcal{Q}_{\bar{\theta}|\bm{\xi}_{\mathrm{N}}}^{(\mathrm{star,prod})} = \frac{M^{2}}{\sum_{j = 1}^{M}[\upsilon^{(j)}]^{-1}} \le \sum_{j = 1}^{M}\upsilon^{(j)} = \mathcal{Q}_{\bar{\theta};\bar{\theta}}^{(\mathrm{star,prod})}. \label{eq:star_product_information}
\end{equation}
If any $\upsilon^{(j)}=0$, choosing $a_{j}=M$ at that sensor and zero elsewhere makes the partial QFI vanish. For equal branch depths and identical product inputs, all branch information values are equal, so
\begin{equation}
	\mathcal{Q}_{\bar{\theta}|\bm{\xi}_{\mathrm{N}}}^{(\mathrm{star,prod})} = \mathcal{Q}_{\bar{\theta};\bar{\theta}}^{(\mathrm{star,prod})} = M\upsilon \le Mq_{0}\left[\sum_{r = 0}^{R}\frac{(\Omega\tau)^{r}}{r!}\right]^{2}. \label{eq:star_product_equal_information}
\end{equation}
The upper bound becomes $Mq_{0}\mathrm{e}^{2\Omega\tau}$ for $R=\infty$. Thus product inputs give linear information scaling for fixed, nonzero branch information, while correlated inputs can attain the quadratic order. In both cases, propagation changes a prefactor fixed by the individual branch depth.

\subsection{Cyclic network with fixed routing} \label{sec:cyclic_fixed_network}
A cyclic network uses one probe to query all sensors sequentially, therefore $K=1$. For a route starting at $S_{s}$, the query order is $s,s+1,\dots,s+M-1$, with sensor labels understood modulo $M$. The depth $\tau_{j}$ belongs to the edge leaving $S_{j}$, and the channel includes the final return to $S_{s}$,
\begin{equation}
	\Phi_{\bm{\theta}}^{(\mathrm{cyc},s)} = \mathcal{P}_{\tau_{s-1}}\circ\mathcal{U}_{\theta_{s-1}}\circ\cdots\circ\mathcal{P}_{\tau_{s}}\circ\mathcal{U}_{\theta_{s}}. \label{eq:cyclic_network_channel}
\end{equation}
In Eq.~\eqref{eq:general_network_channel}, this corresponds to $a(j)=1$, $\pi(m)=s+m-1$, $\mathcal{P}_{0}^{(\mathrm{net})}=\mathcal{I}$, and $\mathcal{P}_{m}^{(\mathrm{net})}=\mathcal{P}_{\tau_{\pi(m)}}$ for $1\le m\le M$. The total depth and reference state are
\begin{equation}
	\Gamma = \sum_{j = 1}^{M}\tau_{j},\qquad \rho_{0}^{(\mathrm{cyc})} = \mathcal{P}_{\Gamma}(\rho_{\mathrm{in}}^{(\mathrm{cyc})}). \label{eq:cyclic_reference_state}
\end{equation}
The $n$th query takes place at sensor $s+n-1$, after depth $l_{s+n-1}^{(s)}=\sum_{k=1}^{n-1}\tau_{s+k-1}$. In particular, $l_{s}^{(s)}=0$, and the remaining depth $\Gamma-l_{j}^{(s)}$ includes the return channel. All queries share the same input responses $V_{r}=\mathcal{C}_{r}(\rho_{\mathrm{in}}^{(\mathrm{cyc})})$. Substituting these depths into Eq.~\eqref{eq:network_input_tangents} gives
\begin{equation}
	T_{j}^{(\mathrm{cyc},s)} = \left(\mathcal{P}_{\Gamma-l_{j}^{(s)}}\circ\mathcal{H}_{S}\circ\mathcal{P}_{l_{j}^{(s)}}\right)(\rho_{\mathrm{in}}^{(\mathrm{cyc})}) = \sum_{r = 0}^{R}\frac{[-l_{j}^{(s)}]^{r}}{r!}\mathcal{P}_{\Gamma}(V_{r}). \label{eq:cyclic_local_tangents}
\end{equation}
Define the route moments by $u_{0}^{(s)}=M$ and $u_{r}^{(s)}=\sum_{j=1}^{M}[l_{j}^{(s)}]^{r}$ for $r\ge1$. Summing the local tangents yields the common-shift response
\begin{equation}
	T_{\bar{\theta}}^{(\mathrm{cyc},s)} = \sum_{j = 1}^{M}T_{j}^{(\mathrm{cyc},s)} = \sum_{r = 0}^{R}\frac{(-1)^{r}u_{r}^{(s)}}{r!}\mathcal{P}_{\Gamma}(V_{r}). \label{eq:cyclic_target_tangent}
\end{equation}
Following the calculation in Eq.~\eqref{eq:network_target_norm_bound}, the triangle inequality and Eq.~\eqref{eq:network_local_information_bound} give
\begin{align}
	\mathcal{Q}_{\bar{\theta};\bar{\theta}}^{(\mathrm{cyc},s)} & = \left\|T_{\bar{\theta}}^{(\mathrm{cyc},s)}\right\|_{\rho_{0}^{(\mathrm{cyc})},\mathrm{SLD}}^{2} \le \left[\sum_{j = 1}^{M}\left\|T_{j}^{(\mathrm{cyc},s)}\right\|_{\rho_{0}^{(\mathrm{cyc})},\mathrm{SLD}}\right]^{2} \nonumber\\
	& \le \left\|\mathcal{P}_{\Gamma}(V_{0})\right\|_{\rho_{0}^{(\mathrm{cyc})},\mathrm{SLD}}^{2}\left[\sum_{r = 0}^{R}\frac{\Omega^{r}u_{r}^{(s)}}{r!}\right]^{2} \le q_{0}\left[\sum_{r = 0}^{R}\frac{\Omega^{r}u_{r}^{(s)}}{r!}\right]^{2}. \label{eq:cyclic_moment_information_bound}
\end{align}
The final inequality follows from Eq.~\eqref{eq:bare_response_contraction}. The retained bare-sensing information enters as a common factor, while the accumulated query depths enter through the route moments.

For equal edge depths $\tau_{j}=\tau$, the total depth is $\Gamma=M\tau$, and the query depths run through $0,\tau,\dots,(M-1)\tau$ for every starting sensor. The moments are independent of $s$. For $r\ge1$, monotonicity of $x^{r}$ gives
\begin{equation}
	u_{r} = \tau^{r}\sum_{\ell = 0}^{M-1}\ell^{r} \le \tau^{r}\int_{0}^{M}x^{r}\,\mathrm{d}x = \frac{M\Gamma^{r}}{r+1}. \label{eq:cyclic_equal_depth_moments}
\end{equation}
Together with $u_{0}=M$, Eq.~\eqref{eq:cyclic_moment_information_bound} then yields the bound in Eq.~(8) of the Letter,
\begin{equation}
	\mathcal{Q}_{\bar{\theta};\bar{\theta}}^{(\mathrm{cyc},s)} \le M^{2}q_{0}\left[\sum_{r = 0}^{R}\frac{(\Omega\Gamma)^{r}}{(r+1)!}\right]^{2}. \label{eq:cyclic_finite_depth_bound}
\end{equation}
At fixed $\tau>0$ and finite $R$, the highest route moment obeys $u_{R}\sim\tau^{R}M^{R+1}/(R+1)$. For unitary propagation and a fixed admissible input with $V_{R}\ne0$, SLD isometry makes this highest-order response dominate Eq.~\eqref{eq:cyclic_target_tangent}, giving
\begin{equation}
	\mathcal{Q}_{\bar{\theta};\bar{\theta}}^{(\mathrm{cyc},s)} \sim \frac{\tau^{2R}}{[(R+1)!]^{2}}\left\|V_{R}\right\|_{\rho_{\mathrm{in}}^{(\mathrm{cyc})},\mathrm{SLD}}^{2}M^{2R+2}. \label{eq:cyclic_polynomial_scaling}
\end{equation}
This attains the information scaling allowed by Eq.~\eqref{eq:cyclic_finite_depth_bound}. The additional factor $M^{2R}$ arises from accumulating propagation along a route through all sensors.

For a nonterminating hierarchy, the exact discrete moments give the sharper coefficient sum
\begin{equation}
	\sum_{r = 0}^{\infty}\frac{\Omega^{r}u_{r}}{r!} = \sum_{\ell = 0}^{M-1}\mathrm{e}^{\Omega\ell\tau} = \frac{\mathrm{e}^{\Omega\tau M}-1}{\mathrm{e}^{\Omega\tau}-1}. \label{eq:cyclic_exponential_moments}
\end{equation}
The ratio is understood as $M$ at $\Omega\tau=0$. Substitution into Eq.~\eqref{eq:cyclic_moment_information_bound} proves Eq.~(9) of the Letter,
\begin{equation}
	\mathcal{Q}_{\bar{\theta};\bar{\theta}}^{(\mathrm{cyc},s)} \le q_{0}\left[\frac{\mathrm{e}^{\Omega\tau M}-1}{\mathrm{e}^{\Omega\tau}-1}\right]^{2}. \label{eq:cyclic_exponential_information_bound}
\end{equation}
Unitary propagation with $V_{r}=(-\Omega)^{r}V_{0}$ and an input saturating the bare-sensing budget attains this bound, since all signed commutator contributions add constructively. At fixed $\Omega\tau>0$, the resulting information grows as $\Theta(\mathrm{e}^{2\Omega\tau M})$. The unitary examples in the End Matter realize the polynomial and exponential orders derived here.

To obtain the partial QFI, note that $T_{j}^{(\mathrm{cyc},s)}-T_{k}^{(\mathrm{cyc},s)}\in\mathcal{N}^{(\mathrm{cyc},s)}$ for any $j,k$. All local tangents therefore have the same SLD-orthogonal projection onto the nuisance complement,
\begin{equation}
	(\mathbb{I}-\Pi_{\mathcal{N}^{(\mathrm{cyc},s)}})T_{j}^{(\mathrm{cyc},s)} = (\mathbb{I}-\Pi_{\mathcal{N}^{(\mathrm{cyc},s)}})T_{s}^{(\mathrm{cyc},s)}. \label{eq:cyclic_equal_projections}
\end{equation}
The first query precedes all propagation, so Eq.~\eqref{eq:cyclic_local_tangents} gives $T_{s}^{(\mathrm{cyc},s)}=\mathcal{P}_{\Gamma}(V_{0})$. Projecting the common-shift tangent thus gives
\begin{equation}
	(\mathbb{I}-\Pi_{\mathcal{N}^{(\mathrm{cyc},s)}})T_{\bar{\theta}}^{(\mathrm{cyc},s)} = M(\mathbb{I}-\Pi_{\mathcal{N}^{(\mathrm{cyc},s)}})\mathcal{P}_{\Gamma}(V_{0}). \label{eq:cyclic_projected_target}
\end{equation}
Equation~\eqref{eq:partial_projection}, contraction of the orthogonal projection, and SLD monotonicity now yield
\begin{align}
	\mathcal{Q}_{\bar{\theta}|\bm{\xi}_{\mathrm{N}}}^{(\mathrm{cyc},s)} & = M^{2}\left\|(\mathbb{I}-\Pi_{\mathcal{N}^{(\mathrm{cyc},s)}})\mathcal{P}_{\Gamma}(V_{0})\right\|_{\rho_{0}^{(\mathrm{cyc})},\mathrm{SLD}}^{2} \nonumber\\
	& \le M^{2}\left\|\mathcal{P}_{\Gamma}(V_{0})\right\|_{\rho_{0}^{(\mathrm{cyc})},\mathrm{SLD}}^{2} \le M^{2}\left\|V_{0}\right\|_{\rho_{\mathrm{in}}^{(\mathrm{cyc})},\mathrm{SLD}}^{2} \le M^{2}q_{0}. \label{eq:cyclic_partial_information_bound}
\end{align}
This argument holds at every commutator depth and uses only the bare-sensing input budget. The collective propagation-induced correction $T_{\bar{\theta}}^{(\mathrm{cyc},s)}-M\mathcal{P}_{\Gamma}(V_{0})=\sum_{j}(T_{j}^{(\mathrm{cyc},s)}-T_{s}^{(\mathrm{cyc},s)})$ is a nuisance tangent and is removed by the projection. Thus fixed routing leaves the accessible information bounded by the bare-sensing benchmark, even when the pure QFI exhibits a stronger scaling.

\section{Permutation symmetrization and cyclic causal routing}
\subsection{Target--nuisance orthogonality and permutation symmetrization} \label{sec:permutation_symmetrization}
A cyclic network can generate potential information beyond the bare-sensing benchmark, but nuisance projection prevents fixed routing from accessing it. Network symmetrization balances the local responses to a common shift to recover this enhancement.

For the average target $\bar{\theta}=M^{-1}\sum_{j=1}^{M}\theta_{j}$, the target tangent is $T_{\bar{\theta}}=\sum_{j=1}^{M}T_{j}$, and nuisance tangents are zero-sum combinations of the local tangents, as in Eq.~\eqref{eq:average_tangents}. At the reference point, we call a sensing network symmetric with respect to this target when all local tangents have the same SLD overlap with $T_{\bar{\theta}}$,
\begin{equation}
	\left\langle T_{\bar{\theta}},T_{j}\right\rangle_{\rho_{0},\mathrm{SLD}} = \lambda \qquad\text{for every }j. \label{eq:symmetric_target_overlaps}
\end{equation}
Physically, every sensor then contributes equally to the local distinguishability of a common shift. For any nuisance tangent $T_{\mathrm{N}}=\sum_{j=1}^{M}a_{j}T_{j}$ with $\sum_{j=1}^{M}a_{j}=0$, this balance gives
\begin{equation}
	\left\langle T_{\bar{\theta}},T_{\mathrm{N}}\right\rangle_{\rho_{0},\mathrm{SLD}} = \sum_{j=1}^{M}a_{j}\left\langle T_{\bar{\theta}},T_{j}\right\rangle_{\rho_{0},\mathrm{SLD}} = \lambda\sum_{j=1}^{M}a_{j} = 0. \label{eq:balanced_nuisance_overlap}
\end{equation}
Thus $T_{\bar{\theta}}\perp_{\mathrm{SLD}}\mathcal{N}$, and Eq.~\eqref{eq:partial_projection} gives $\mathcal{Q}_{\bar{\theta}|\bm{\xi}_{\mathrm{N}}}=\mathcal{Q}_{\bar{\theta};\bar{\theta}}$. Conversely, orthogonality to every difference $T_{j}-T_{k}$ makes all target overlaps equal.

The same condition has a matrix representation. Since the QFIM is the local-tangent Gram matrix, $[\mathcal{Q}_{\bm{\theta}}\bm{1}]_{j}=\langle T_{j},T_{\bar{\theta}}\rangle_{\rho_{0},\mathrm{SLD}}$, where $\bm{1}=(1,\dots,1)^{\mathsf{T}}$. Hence
\begin{equation}
	\mathcal{Q}_{\bm{\theta}}\bm{1} = \lambda\bm{1} \quad\Longleftrightarrow\quad T_{\bar{\theta}}\perp_{\mathrm{SLD}}\mathcal{N}, \label{eq:orthogonality_criterion}
\end{equation}
with $\lambda =\mathcal{Q}_{\bar{\theta};\bar{\theta}}/M$.

A sufficient way to realize this symmetry is to make the sensing roles equivalent under a transitive group of sensor permutations, including the effects of probe preparation and propagation histories. At the local level, these permutations preserve all pairwise SLD overlaps, giving $P_{h}\mathcal{Q}_{\bm{\theta}}P_{h}^{\mathsf{T}}=\mathcal{Q}_{\bm{\theta}}$, where $P_{h}\bm{e}_{j}=\bm{e}_{h(j)}$. Since $P_{h}\bm{1}=\bm{1}$, the vector $\mathcal{Q}_{\bm{\theta}}\bm{1}$ is also invariant. Transitivity maps any sensor to any other, forcing its components to be equal. The network therefore satisfies Eq.~\eqref{eq:symmetric_target_overlaps}. Identical branch dynamics with a permutation-symmetric input in a star-type network provide one example.

Such response symmetry can also be created by sampling different sensing configurations. Let $\mathcal{G}\le\mathcal{S}_{M}$ be a subgroup of the permutations of $M$ sensors, with identity $e$. Each $g\in\mathcal{G}$ labels a physically realizable configuration with output $\rho_{\mathrm{out}}^{(g)}(\bm{\theta})$. The configurations encode the same physical parameters and use the same sensor-query budget. Uniformly selecting one configuration per trial and retaining its label gives
\begin{equation}
	\rho_{\mathrm{out}}^{(\mathrm{sym})}(\bm{\theta}) = \frac{1}{|\mathcal{G}|}\sum_{g\in\mathcal{G}}|g\rangle\langle g|\otimes\rho_{\mathrm{out}}^{(g)}(\bm{\theta}). \label{eq:permutation_symmetrized_output}
\end{equation}
The selection probabilities are independent of $\bm{\theta}$. At $\bm{\theta}=\bm{0}$, write $\rho_{0}^{(g)}=\rho_{\mathrm{out}}^{(g)}(\bm{0})$ and $T_{j}^{(g)}=\partial_{\theta_{j}}\rho_{\mathrm{out}}^{(g)}|_{\bm{0}}$. We impose the following three conditions.
\begin{enumerate}
	\item[(i)] The group $\mathcal{G}$ acts transitively on the sensor labels.
	\item[(ii)] The local responses are permutation covariant. For each $g$, a real linear map $\mathcal{R}_{g}$ on the span of the reference tangents satisfies
	\begin{equation}
		T_{j}^{(g)} = \mathcal{R}_{g}\left(T_{g^{-1}(j)}^{(e)}\right) \qquad\text{for every }j. \label{eq:permutation_response_covariance}
	\end{equation}
	The map is common to all sensors. If $g$ assigns sensor $g(k)$ to reference sensing role $k$, then sensor $j$ takes role $g^{-1}(j)$.
	\item[(iii)] These maps preserve the SLD metric at the corresponding reference states,
	\begin{equation}
		\left\langle\mathcal{R}_{g}(X),\mathcal{R}_{g}(Y)\right\rangle_{\rho_{0}^{(g)},\mathrm{SLD}} = \langle X,Y\rangle_{\rho_{0}^{(e)},\mathrm{SLD}} \label{eq:permutation_sld_isometry}
	\end{equation}
	for all $X,Y$ in the span of the reference tangents.
\end{enumerate}
The last condition holds, for example, when the configurations differ by a known output unitary with $\rho_{0}^{(g)}=U_{g}\rho_{0}^{(e)}U_{g}^{\dagger}$ and $\mathcal{R}_{g}(X)=U_{g}XU_{g}^{\dagger}$. It also holds for the identity map when the configurations share a reference state, as in cyclic causal routing (CCR) below. The three conditions make the target orthogonal to the nuisance space while preserving the reference configuration's entire potential information per trial. An optimized reference value is therefore retained by the symmetrization.

To prove this statement, first consider the SLD metric of the retained-label output. Write $X^{(\mathrm{sym})}=|\mathcal{G}|^{-1}\sum_{g}|g\rangle\langle g|\otimes X^{(g)}$ and define $Y^{(\mathrm{sym})}$ similarly. The reference state has the same classical block weights. Substitution into the spectral metric in Eq.~\eqref{eq:sld_metric} cancels one of the two factors $|\mathcal{G}|^{-1}$ in each block and gives
\begin{equation}
	\left\langle X^{(\mathrm{sym})},Y^{(\mathrm{sym})}\right\rangle_{\rho_{0}^{(\mathrm{sym})},\mathrm{SLD}} = \frac{1}{|\mathcal{G}|}\sum_{g\in\mathcal{G}}\left\langle X^{(g)},Y^{(g)}\right\rangle_{\rho_{0}^{(g)},\mathrm{SLD}}. \label{eq:retained_label_sld_metric}
\end{equation}
The QFIM of the ensemble is consequently the average of the configuration QFIMs. Permutation covariance and SLD isometry give $\mathcal{Q}_{\bm{\theta}}^{(g)}=P_{g}\mathcal{Q}_{\bm{\theta}}^{(e)}P_{g}^{\mathsf{T}}$, hence
\begin{equation}
	\mathcal{Q}_{\bm{\theta}}^{(\mathrm{sym})} = \frac{1}{|\mathcal{G}|}\sum_{g\in\mathcal{G}}P_{g}\mathcal{Q}_{\bm{\theta}}^{(e)}P_{g}^{\mathsf{T}}. \label{eq:permutation_averaged_qfim}
\end{equation}
The target tangents obey $T_{\bar{\theta}}^{(g)}=\mathcal{R}_{g}(T_{\bar{\theta}}^{(e)})$, and transitivity makes $g^{-1}(j)$ take each sensor label exactly $|\mathcal{G}|/M$ times. Equation~\eqref{eq:retained_label_sld_metric} therefore yields
\begin{equation}
	\left\langle T_{\bar{\theta}}^{(\mathrm{sym})},T_{j}^{(\mathrm{sym})}\right\rangle_{\rho_{0}^{(\mathrm{sym})},\mathrm{SLD}} = \frac{1}{|\mathcal{G}|}\sum_{g\in\mathcal{G}}\left\langle T_{\bar{\theta}}^{(e)},T_{g^{-1}(j)}^{(e)}\right\rangle_{\rho_{0}^{(e)},\mathrm{SLD}} = \frac{\mathcal{Q}_{\bar{\theta};\bar{\theta}}^{(e)}}{M}. \label{eq:symmetrized_target_overlap}
\end{equation}
The ensemble nuisance tangents use the same zero-sum coefficients in every classical block because the unknown parameters refer to the same physical sensors. Applying Eq.~\eqref{eq:orthogonality_criterion} and summing Eq.~\eqref{eq:symmetrized_target_overlap} over $j$ gives
\begin{equation}
	\mathcal{Q}_{\bar{\theta}|\bm{\xi}_{\mathrm{N}}}^{(\mathrm{sym})} = \mathcal{Q}_{\bar{\theta};\bar{\theta}}^{(\mathrm{sym})} = \mathcal{Q}_{\bar{\theta};\bar{\theta}}^{(e)}. \label{eq:permutation_information_recovery}
\end{equation}
The full reference target information therefore determines the locally attainable precision through Supplementary Note 1.1.

\subsection{Cyclic causal routing} \label{sec:cyclic_causal_routing}
CCR implements this symmetrization on a homogeneous cyclic network. All sensors have the same sensing generator $H_{S}$, all links have the same propagation generator $\mathcal{L}_{P}$ and depth $\tau$, and every route uses the same input $\rho_{\mathrm{in}}^{(\mathrm{cyc})}$. A classical control selects the starting sensor $s$ uniformly, after which a single probe queries each sensor once and returns to the starting node. Each trial uses the same $M$ queries and total depth $\Gamma=M\tau$ as a fixed route. Retaining the control label gives
\begin{equation}
	\rho_{\mathrm{con}} = \frac{1}{M}\sum_{s=1}^{M}|s\rangle\langle s|,\qquad \rho_{\mathrm{out}}^{(\mathrm{CCR})}(\bm{\theta}) = \frac{1}{M}\sum_{s=1}^{M}|s\rangle\langle s|\otimes\rho_{\mathrm{out}}^{(\mathrm{cyc},s)}(\bm{\theta}), \label{eq:ccr_retained_route_output}
\end{equation}
where $\rho_{\mathrm{out}}^{(\mathrm{cyc},s)}=\Phi_{\bm{\theta}}^{(\mathrm{cyc},s)}(\rho_{\mathrm{in}}^{(\mathrm{cyc})})$ uses the channel in Eq.~\eqref{eq:cyclic_network_channel}. At the weak-signal point, every route has the same reference state $\rho_{0}^{(\mathrm{cyc})}=\mathcal{P}_{\Gamma}(\rho_{\mathrm{in}}^{(\mathrm{cyc})})$, so
\begin{equation}
	\rho_{0}^{(\mathrm{CCR})} = \rho_{\mathrm{con}}\otimes\rho_{0}^{(\mathrm{cyc})},\qquad T_{j}^{(\mathrm{CCR})} = \frac{1}{M}\sum_{s=1}^{M}|s\rangle\langle s|\otimes T_{j}^{(\mathrm{cyc},s)}. \label{eq:ccr_reference_tangents}
\end{equation}

The cyclic permutations $g_{s}(j)=1+[(j+s-2)\bmod M]$ form a transitive group of $M$ elements, with $g_{1}=e$. The depth preceding the query at sensor $j$ on route $s$ is $l_{j}^{(s)}=[(j-s)\bmod M]\tau$. Equation~\eqref{eq:cyclic_local_tangents} then gives
\begin{equation}
	T_{j}^{(\mathrm{cyc},s)} = \left(\mathcal{P}_{\Gamma-l_{j}^{(s)}}\circ\mathcal{H}_{S}\circ\mathcal{P}_{l_{j}^{(s)}}\right)\!\left(\rho_{\mathrm{in}}^{(\mathrm{cyc})}\right) = T_{g_{s}^{-1}(j)}^{(\mathrm{cyc},1)},\qquad g_{s}^{-1}(j) = 1+[(j-s)\bmod M]. \label{eq:ccr_cyclic_covariance}
\end{equation}
Thus the route responses satisfy permutation covariance with the identity map. Their common reference state makes this map an SLD isometry, establishing all three conditions of the preceding construction for both unitary and noisy propagation. Transitivity requires at least $M$ group elements to map any sensor to all $M$ labels. The cyclic group attains this minimum within the group construction.

The response balance can also be seen directly. On a fixed route, the sensors occupy all query positions once. For a fixed sensor, varying the starting node assigns it to the same positions once. Both sets of responses therefore sample the depths $0,\tau,\dots,(M-1)\tau$, giving
\begin{equation}
	T_{\bar{\theta}}^{(\mathrm{cyc},s)} = \sum_{k=1}^{M}T_{k}^{(\mathrm{cyc},s)} = T_{\bar{\theta}}^{(\mathrm{cyc},1)},\qquad \sum_{s=1}^{M}T_{j}^{(\mathrm{cyc},s)} = T_{\bar{\theta}}^{(\mathrm{cyc},1)} \quad\text{for every }j. \label{eq:ccr_response_balance}
\end{equation}
In particular, the target tangent is independent of the route, and $T_{\bar{\theta}}^{(\mathrm{CCR})}=\rho_{\mathrm{con}}\otimes T_{\bar{\theta}}^{(\mathrm{cyc},1)}$. Applying the retained-label metric in Eq.~\eqref{eq:retained_label_sld_metric} and then Eq.~\eqref{eq:ccr_response_balance}, we obtain
\begin{align}
	\left\langle T_{\bar{\theta}}^{(\mathrm{CCR})},T_{j}^{(\mathrm{CCR})}\right\rangle_{\rho_{0}^{(\mathrm{CCR})},\mathrm{SLD}} &= \frac{1}{M}\sum_{s=1}^{M}\left\langle T_{\bar{\theta}}^{(\mathrm{cyc},1)},T_{j}^{(\mathrm{cyc},s)}\right\rangle_{\rho_{0}^{(\mathrm{cyc})},\mathrm{SLD}} \nonumber\\
	&= \frac{1}{M}\left\|T_{\bar{\theta}}^{(\mathrm{cyc},1)}\right\|_{\rho_{0}^{(\mathrm{cyc})},\mathrm{SLD}}^{2} = \frac{\mathcal{Q}_{\bar{\theta};\bar{\theta}}^{(\mathrm{cyc},1)}}{M}. \label{eq:ccr_equal_target_overlaps}
\end{align}
This recovers Eq.~(12) of the Letter and establishes $T_{\bar{\theta}}^{(\mathrm{CCR})}\perp_{\mathrm{SLD}}\mathcal{N}^{(\mathrm{CCR})}$. Nuisance variations act on the same physical parameters in all routes, so projection uses the retained-label model.

CCR consequently converts the full potential information of each route into accessible information, as stated in Eq.~(13) of the Letter. Substituting the target response from Eq.~\eqref{eq:cyclic_target_tangent} gives the exact expression
\begin{align}
	\mathcal{Q}_{\bar{\theta}|\bm{\xi}_{\mathrm{N}}}^{(\mathrm{CCR})} &= \mathcal{Q}_{\bar{\theta};\bar{\theta}}^{(\mathrm{CCR})} = \mathcal{Q}_{\bar{\theta};\bar{\theta}}^{(\mathrm{cyc},s)} \nonumber\\
	&= \left\|\sum_{r=0}^{R}\frac{(-1)^{r}u_{r}}{r!}\mathcal{P}_{\Gamma}(V_{r})\right\|_{\rho_{0}^{(\mathrm{cyc})},\mathrm{SLD}}^{2}, \label{eq:ccr_exact_information}
\end{align}
where $u_{0}=M$ and $u_{r}=\tau^{r}\sum_{\ell=0}^{M-1}\ell^{r}$ for $r\ge1$. The cyclic potential-information bounds derived in Supplementary Note 2.2 now apply directly to the partial QFI. For finite commutator depth, Eq.~\eqref{eq:cyclic_finite_depth_bound} yields
\begin{equation}
	\mathcal{Q}_{\bar{\theta}|\bm{\xi}_{\mathrm{N}}}^{(\mathrm{CCR})} \le M^{2}q_{0}\left[\sum_{r=0}^{R}\frac{(\Omega\Gamma)^{r}}{(r+1)!}\right]^{2}. \label{eq:ccr_finite_depth_bound}
\end{equation}
For unitary propagation, a fixed input with $V_{R}\ne0$, and fixed $\tau>0$, the leading route moment and SLD isometry give
\begin{equation}
	\mathcal{Q}_{\bar{\theta}|\bm{\xi}_{\mathrm{N}}}^{(\mathrm{CCR})} \sim \frac{\tau^{2R}M^{2R+2}}{[(R+1)!]^{2}}\|V_{R}\|_{\rho_{\mathrm{in}}^{(\mathrm{cyc})},\mathrm{SLD}}^{2}, \label{eq:ccr_polynomial_scaling}
\end{equation}
attaining the optimal order $\Theta(M^{2R+2})$ established in Eq.~\eqref{eq:cyclic_polynomial_scaling}. For a nonterminating hierarchy, Eq.~\eqref{eq:cyclic_exponential_information_bound} instead gives
\begin{equation}
	\mathcal{Q}_{\bar{\theta}|\bm{\xi}_{\mathrm{N}}}^{(\mathrm{CCR})} \le q_{0}\left[\frac{\mathrm{e}^{\Omega\tau M}-1}{\mathrm{e}^{\Omega\tau}-1}\right]^{2}. \label{eq:ccr_exponential_bound}
\end{equation}
The unitary squeezing example in the End Matter attains this bound and hence the optimal exponential scaling $\Theta(\mathrm{e}^{2\Omega\tau M})$ at fixed $\Omega\tau>0$. The translation example there realizes the finite-depth polynomial scaling. In noisy networks, Eq.~\eqref{eq:ccr_exact_information} retains the propagated response operators $\mathcal{P}_{\Gamma}(V_{r})$ and therefore includes the information contraction discussed in Supplementary Note 1.2.

Finally, target--nuisance orthogonality also simplifies the locally optimal readout. Since the target tangent and reference state have the same probe block on every route, the efficient SLD is
\begin{equation}
	L_{\mathrm{eff}}^{(\mathrm{CCR})} = I_{\mathrm{con}}\otimes\mathcal{J}_{\rho_{0}^{(\mathrm{cyc})}}^{+}\left(T_{\bar{\theta}}^{(\mathrm{cyc},1)}\right). \label{eq:ccr_efficient_sld}
\end{equation}
The same probe observable can therefore be measured for every selected route. Its spectral measurement, with the locally unbiased normalization in Eq.~\eqref{eq:efficient_estimator}, attains $\mathrm{Var}(\hat{\bar{\theta}})=[\nu\mathcal{Q}_{\bar{\theta}|\bm{\xi}_{\mathrm{N}}}^{(\mathrm{CCR})}]^{-1}$ for $\nu$ independent trials at the reference point.

\section{Metrological information in diffusion and dissipative networks}
\subsection{QFIM calculation for Gaussian inputs} \label{sec:gaussian_qfim}
The practical examples in the Letter use Gaussian probes and propagation channels. Quadratic-phase sensing under random displacements changes the covariance, while displacement sensing under attenuation changes the first moments. We calculate both responses from the Gaussian SLD equation.

For an $n$-mode state $\rho$, write $\bm{Z}=(X_{1},\dots,X_{n},P_{1},\dots,P_{n})^{\mathsf{T}}$. The mean vector and full covariance matrix are
\begin{equation}
	\bm{m}[\rho] = \mathrm{Tr}(\rho\bm{Z}),\qquad [\Sigma[\rho]]_{\mu\nu} = \frac{1}{2}\mathrm{Tr}\!\left[\rho\{Z_{\mu}-m_{\mu}[\rho],Z_{\nu}-m_{\nu}[\rho]\}\right],\qquad [Z_{\mu},Z_{\nu}] = \mathrm{i}J_{\mu\nu},\qquad J = \begin{pmatrix}0&I\\-I&0\end{pmatrix}. \label{eq:gaussian_moment_conventions}
\end{equation}
Greek indices label quadrature components and run from $1$ to $2n$. We take $n=1$ for a cyclic route and $n=M$ for the star.

The single-mode input $\rho_{\mathrm{in}}^{(\mathrm{cyc})}=|\psi_{v}\rangle\langle\psi_{v}|$ has zero mean and $\Sigma[\rho_{\mathrm{in}}^{(\mathrm{cyc})}]=\mathrm{diag}(v,1/(4v))$. The product star uses $|\psi_{v}\rangle^{\otimes M}$. For the correlated star input $\rho_{\mathrm{in}}^{(\mathrm{star})}=|\Psi_{v,\beta}\rangle\langle\Psi_{v,\beta}|$, we retain the Letter's notation for the input position, momentum, and position--momentum covariance blocks,
\begin{equation}
	\Sigma[\rho_{\mathrm{in}}^{(\mathrm{star})}] = \begin{pmatrix}C_{X}&C_{XP}\\C_{XP}^{\mathsf{T}}&C_{P}\end{pmatrix},\qquad C_{X} = v\left[\beta I+(1-\beta)\bm{1}\bm{1}^{\mathsf{T}}\right],\qquad C_{P} = \frac{1}{4}C_{X}^{-1},\qquad C_{XP} = 0. \label{eq:gaussian_input_covariances}
\end{equation}
Here $0<\beta<1$, and setting $\beta=1$ gives the product input. Define
\begin{equation}
	\Lambda_{M} = \beta+M(1-\beta). \label{eq:gaussian_collective_variance_factor}
\end{equation}
The collective position mode $X_{+}=M^{-1/2}\sum_{j=1}^{M}X_{j}$ has variance $v\Lambda_{M}$, and the $M-1$ orthogonal relative modes each have variance $v\beta$. Every physical sensor mode has position variance $v$. Both star inputs are pure, so displacement sensing has the local budget $q_{0}=4\mathrm{Var}_{\rho_{\mathrm{in}}^{(\mathrm{star})}}(X_{j})=4v$. Their Gaussian fourth moment $\mathrm{Tr}[\rho_{\mathrm{in}}^{(\mathrm{star})}X_{j}^{4}]=3v^{2}$ similarly gives $q_{0}=4\mathrm{Var}_{\rho_{\mathrm{in}}^{(\mathrm{star})}}(X_{j}^{2})=8v^{2}$ for quadratic-phase sensing. The same calculation for $\rho_{\mathrm{in}}^{(\mathrm{cyc})}$ uses $X$ in place of $X_{j}$.

For a parameterized Gaussian family $\rho(\bm{\theta})$, let $\rho_{0}=\rho(\bm{0})$, $\Sigma=\Sigma[\rho_{0}]$, and $\Delta\bm{Z}=\bm{Z}-\bm{m}[\rho_{0}]$. We denote the moment derivatives along the local tangent $T_{j}$ by
\begin{equation}
	\partial_{j}\bm{m} = \left.\frac{\partial\bm{m}[\rho(\bm{\theta})]}{\partial\theta_{j}}\right|_{\bm{0}},\qquad \partial_{j}\Sigma = \left.\frac{\partial\Sigma[\rho(\bm{\theta})]}{\partial\theta_{j}}\right|_{\bm{0}}. \label{eq:gaussian_moment_derivatives}
\end{equation}
Thus $j$ labels a sensing parameter, whereas $(\partial_{j}\Sigma)_{\mu\nu}$ specifies a matrix component of its covariance response. Equivalently, $(\partial_{j}\Sigma)_{\mu\nu}=\mathrm{Tr}[T_{j}\{\Delta Z_{\mu},\Delta Z_{\nu}\}]/2$. Derivatives are taken on the parameterized state before evaluation at the reference point. An SLD representative can be chosen quadratic in the centered quadratures~\cite{Monras_2013,Gao_Lee_2014},
\begin{equation}
	L_{j} = \Delta\bm{Z}^{\mathsf{T}}B_{j}\Delta\bm{Z}-\mathrm{Tr}(B_{j}\Sigma)+\bm{b}_{j}^{\mathsf{T}}\Delta\bm{Z}, \label{eq:gaussian_sld_ansatz}
\end{equation}
Here $B_{j}=B_{j}^{\mathsf{T}}\in\mathbb{R}^{2n\times2n}$ is the matrix of quadratic coefficients in the SLD associated with $\theta_{j}$, and $\bm{b}_{j}\in\mathbb{R}^{2n}$ contains its linear coefficients. They are determined by the moment responses $\partial_{j}\Sigma$ and $\partial_{j}\bm{m}$ through the equations below. The constant term enforces $\mathrm{Tr}(\rho_{0}L_{j})=0$.

The coefficients follow by taking moments of $T_{j}=(\rho_{0}L_{j}+L_{j}\rho_{0})/2$. Odd centered Gaussian moments vanish, so the first moments give $\partial_{j}\bm{m}=\Sigma\bm{b}_{j}$. To evaluate the second moments, introduce $A_{\mu\nu}=\{\Delta Z_{\mu},\Delta Z_{\nu}\}/2-[\Sigma]_{\mu\nu}I$. Gaussian fourth-moment factorization, with $\mathrm{Tr}(\rho_{0}\Delta Z_{\mu}\Delta Z_{\nu})=[\Sigma]_{\mu\nu}+\mathrm{i}J_{\mu\nu}/2$, gives
\begin{equation}
	\frac{1}{2}\mathrm{Tr}\!\left[\rho_{0}\{A_{\mu\nu},A_{\kappa\lambda}\}\right] = [\Sigma]_{\mu\kappa}[\Sigma]_{\nu\lambda}+[\Sigma]_{\mu\lambda}[\Sigma]_{\nu\kappa}-\frac{1}{4}\left(J_{\mu\kappa}J_{\nu\lambda}+J_{\mu\lambda}J_{\nu\kappa}\right). \label{eq:gaussian_quadratic_pairing}
\end{equation}
Equation~\eqref{eq:gaussian_quadratic_pairing} gives the Gram matrix of the centered quadratic observables. Contracting it with the unknown coefficients $(B_{j})_{\kappa\lambda}$ yields the equations that determine $B_{j}$ and $\bm{b}_{j}$,
\begin{equation}
	\bm{b}_{j} = \Sigma^{-1}\partial_{j}\bm{m},\qquad \partial_{j}\Sigma = 2\Sigma B_{j}\Sigma+\frac{1}{2}JB_{j}J. \label{eq:gaussian_sld_moment_equations}
\end{equation}
The term involving $J$ accounts for the noncommuting quadratures. Evaluating $\mathrm{Tr}(T_{j}L_{k})$ from the moment responses gives
\begin{equation}
	[\mathcal{Q}_{\bm{\theta}}]_{jk} = \mathrm{Tr}(T_{j}L_{k}) = \mathrm{Tr}\left[(\partial_{j}\Sigma)B_{k}\right]+(\partial_{j}\bm{m})^{\mathsf{T}}\Sigma^{-1}(\partial_{k}\bm{m}). \label{eq:gaussian_qfim_moments}
\end{equation}
For direct matrix evaluation, let $\operatorname{vec}$ stack matrix columns. Vectorizing Eq.~\eqref{eq:gaussian_sld_moment_equations} gives
\begin{equation}
	[\mathcal{Q}_{\bm{\theta}}]_{jk} = \operatorname{vec}(\partial_{j}\Sigma)^{\mathsf{T}}\left(2\Sigma\otimes\Sigma-\frac{1}{2}J\otimes J\right)^{+}\operatorname{vec}(\partial_{k}\Sigma)+(\partial_{j}\bm{m})^{\mathsf{T}}\Sigma^{-1}(\partial_{k}\bm{m}). \label{eq:gaussian_qfim_vectorized}
\end{equation}
The covariance $\Sigma$ is positive definite for the finite-squeezing states used here. The quadratic coefficient map can nevertheless be singular, including at a pure Gaussian reference. For the finite-SLD Gaussian tangents used here, the covariance derivative lies in the range of this map, and its Moore--Penrose inverse fixes the coefficients. Adding a coefficient in its kernel gives zero SLD variance and leaves the QFIM unchanged.

For a centered single-mode reference with $\bm{Z}=(X,P)^{\mathsf{T}}$ and diagonal $\Sigma$, a response with only an off-diagonal covariance derivative has
\begin{equation}
	B_{j} = \frac{(\partial_{j}\Sigma)_{12}}{2[\Sigma]_{11}[\Sigma]_{22}+1/2}\begin{pmatrix}0&1\\1&0\end{pmatrix},\qquad [\mathcal{Q}_{\bm{\theta}}]_{jk} = \frac{(\partial_{j}\Sigma)_{12}(\partial_{k}\Sigma)_{12}}{[\Sigma]_{11}[\Sigma]_{22}+1/4}. \label{eq:gaussian_shear_qfim}
\end{equation}
If only the means change, one can take $B_{j}=0$, and the QFIM is $(\partial_{j}\bm{m})^{\mathsf{T}}\Sigma^{-1}(\partial_{k}\bm{m})$.

For each network, we write $\Sigma^{(\mathrm{net})}=\Sigma[\rho_{0}^{(\mathrm{net})}]$ for its full reference covariance. The derivatives in Eq.~\eqref{eq:gaussian_moment_derivatives} act on the corresponding output family $\rho_{\mathrm{out}}^{(\mathrm{net})}(\bm{\theta})$. We apply the Gaussian formulas to the star output or to each cyclic route, then average the route QFIMs using the retained-label metric in Eq.~\eqref{eq:retained_label_sld_metric}.

\subsection{Random-displacement propagation} \label{sec:random_displacement}
We consider quadratic-phase sensing with $H_{S}=X^{2}$ and random position displacements generated by $\mathcal{L}_{P}(\rho)=-d[P,[P,\rho]]/2$, where $d>0$. Over propagation depth $l$, the channel is
\begin{equation}
	\mathcal{P}_{l}(\rho) = \int_{\mathbb{R}}\frac{\mathrm{d}y}{\sqrt{2\pi dl}}\,\mathrm{e}^{-y^{2}/(2dl)}\mathrm{e}^{-\mathrm{i}yP}\rho\,\mathrm{e}^{\mathrm{i}yP}. \label{eq:diffusion_gaussian_channel}
\end{equation}
It leaves the first moments unchanged and adds $dl$ to the position variance. The sensing unitary obeys $\mathcal{U}_{\theta}^{\dagger}(P)=P-2\theta X$, so it produces a momentum shear. We use $q_{0}=8v^{2}$ and the dimensionless single-link diffusion strength $\chi=d\tau/(2v)$, as in the Letter.

On a cyclic route starting at $s$, $\ell_{j}^{(s)}=[(j-s)\bmod M]$ counts the links traversed before querying sensor $j$, and $l_{j}^{(s)}=\ell_{j}^{(s)}\tau$ is the preceding depth. After the total depth $\Gamma=M\tau$, the full reference covariance is
\begin{equation}
	\Sigma^{(\mathrm{cyc})} = \Sigma[\rho_{0}^{(\mathrm{cyc})}] = \begin{pmatrix}v(1+2\chi M)&0\\0&1/(4v)\end{pmatrix}. \label{eq:diffusion_cyclic_reference}
\end{equation}
Immediately before query $j$, the position variance is $v+dl_{j}^{(s)}$. The shear therefore gives $(\partial_{j}\Sigma^{(\mathrm{cyc},s)})_{12}=-2(v+dl_{j}^{(s)})$. Subsequent diffusion only adds position noise and leaves this derivative unchanged. Here $\partial_{j}\Sigma^{(\mathrm{cyc},s)}$ denotes the derivative of $\Sigma[\rho_{\mathrm{out}}^{(\mathrm{cyc},s)}(\bm{\theta})]$ at $\bm{0}$, as in Eq.~\eqref{eq:gaussian_moment_derivatives}. All mean and diagonal-covariance derivatives vanish, so
\begin{equation}
	\partial_{j}\bm{m}^{(\mathrm{cyc},s)} = \bm{0},\qquad \partial_{j}\Sigma^{(\mathrm{cyc},s)} = -2v\left(1+2\chi\ell_{j}^{(s)}\right)\begin{pmatrix}0&1\\1&0\end{pmatrix}. \label{eq:diffusion_cyclic_tangent_moments}
\end{equation}
Substituting into Eq.~\eqref{eq:gaussian_shear_qfim}, with $[\Sigma^{(\mathrm{cyc})}]_{11}[\Sigma^{(\mathrm{cyc})}]_{22}+1/4=(1+\chi M)/2$, yields the full fixed-route QFIM,
\begin{equation}
	[\mathcal{Q}_{\bm{\theta}}^{(\mathrm{cyc},s)}]_{jk} = \frac{q_{0}\left(1+2\chi\ell_{j}^{(s)}\right)\left(1+2\chi\ell_{k}^{(s)}\right)}{1+\chi M}. \label{eq:diffusion_cyclic_qfim}
\end{equation}
All these local Gaussian responses are proportional to the first-query response, $T_{s}^{(\mathrm{cyc},s)}=\mathcal{P}_{\Gamma}(V_{0})$. Their covariance derivatives and Eq.~\eqref{eq:diffusion_cyclic_qfim} give
\begin{equation}
	T_{j}^{(\mathrm{cyc},s)} = \left(1+2\chi\ell_{j}^{(s)}\right)\mathcal{P}_{\Gamma}(V_{0}),\qquad \left\|\mathcal{P}_{\Gamma}(V_{0})\right\|_{\rho_{0}^{(\mathrm{cyc})},\mathrm{SLD}}^{2} = \frac{q_{0}}{1+\chi M}. \label{eq:diffusion_response_factorization}
\end{equation}
Uniform cyclic-route averaging gives equal row sums of the CCR QFIM, so Eq.~\eqref{eq:orthogonality_criterion} makes its full target information accessible. Summing the coefficients in Eq.~\eqref{eq:diffusion_response_factorization} yields
\begin{align}
	\mathcal{Q}_{\bar{\theta}|\bm{\xi}_{\mathrm{N}}}^{(\mathrm{CCR})} &= \left[\sum_{\ell = 0}^{M-1}(1+2\chi\ell)\right]^{2}\left\|\mathcal{P}_{\Gamma}(V_{0})\right\|_{\rho_{0}^{(\mathrm{cyc})},\mathrm{SLD}}^{2} \nonumber\\
	&= M^{2}[1+\chi(M-1)]^{2}\times\frac{q_{0}}{1+\chi M}. \label{eq:diffusion_ccr_information}
\end{align}
This proves Eq.~(15) of the Letter. The first factor is the route-depth enhancement, with $M[1+\chi(M-1)]=M+(d/v)u_{1}$ and $u_{1}=\tau M(M-1)/2$. The second is the propagation-degraded input information. At fixed $\chi>0$, the squared collective-response coefficient grows as $M^{4}$, while the retained information decays as $M^{-1}$, giving the leading information $q_{0}\chi M^{3}$. These are the two competing effects of network dynamics identified in Supplementary Note 1.2. The gain over the quadratic benchmark is
\begin{equation}
	\frac{\mathcal{Q}_{\bar{\theta}|\bm{\xi}_{\mathrm{N}}}^{(\mathrm{CCR})}}{M^{2}q_{0}}-1 = \frac{\chi(M-2)+\chi^{2}(M-1)^{2}}{1+\chi M} > 0, \label{eq:diffusion_quadratic_gain}
\end{equation}
for $M\ge 2$.

For fixed routing, the local tangents all point along the same Gaussian shear direction. Their unequal coefficients at $\chi>0$ make a nonzero tangent difference span this direction. The target is consequently a nuisance tangent, giving
\begin{equation}
	\mathcal{Q}_{\bar{\theta}|\bm{\xi}_{\mathrm{N}}}^{(\mathrm{cyc},s)} = 0, \label{eq:diffusion_fixed_information}
\end{equation}
for $\chi>0$ and $M\ge 2$. Without diffusion, the local tangents coincide and both cyclic protocols recover $M^{2}q_{0}$.

These results can also be read directly from the input-response representation. The propagation and sensing superoperators obey
\begin{equation}
	\mathcal{C}_{1} = [\mathcal{L}_{P},\mathcal{H}_{S}] = 2d[P,[X,\,\cdot\,]],\qquad \mathcal{C}_{2} = 0. \label{eq:diffusion_commutator_depth}
\end{equation}
For the Wigner function $W_{\mathrm{in}}$ of $\rho_{\mathrm{in}}^{(\mathrm{cyc})}$, the representations $\mathcal{H}_{S}W=2x\partial_{p}W$ and $\mathcal{C}_{1}W=2d\partial_{x}\partial_{p}W$, together with $\partial_{x}W_{\mathrm{in}}=-xW_{\mathrm{in}}/v$, give $V_{1}=-(d/v)V_{0}$. Linearity of propagation preserves this proportionality. Homogeneity of the SLD norm therefore gives the cyclic response-growth scale in Eq.~\eqref{eq:network_response_growth},
\begin{equation}
	\Omega = \frac{d}{v} = \frac{2\chi}{\tau}, \label{eq:diffusion_cyclic_growth_scale}
\end{equation}
with noncommutative depth $R=1$. Substitution of the input responses into Eq.~\eqref{eq:cyclic_local_tangents} recovers Eq.~\eqref{eq:diffusion_response_factorization}.

For the star network, every branch propagates for depth $\tau$ before sensing. With $E_{j}=\bm{e}_{j}\bm{e}_{j}^{\mathsf{T}}$, the output covariance and local derivatives are
\begin{equation}
	\Sigma^{(\mathrm{star})} = \begin{pmatrix}C_{X}+d\tau I&0\\0&C_{X}^{-1}/4\end{pmatrix},\qquad \partial_{j}\Sigma^{(\mathrm{star})} = \begin{pmatrix}0&-2(C_{X}+d\tau I)E_{j}\\-2E_{j}(C_{X}+d\tau I)&0\end{pmatrix},\qquad \partial_{j}\bm{m}^{(\mathrm{star})} = \bm{0}. \label{eq:diffusion_star_tangent_moments}
\end{equation}
These moments, together with Eqs.~\eqref{eq:gaussian_sld_moment_equations} and~\eqref{eq:gaussian_qfim_moments}, determine the full star QFIM. To obtain the target information, apply the same orthogonal transformation to positions and momenta to diagonalize $C_{X}$. This preserves the canonical commutators and the common-shift generator $\sum_{j=1}^{M}X_{j}^{2}$. The normal modes are independent, with input position variances $c_{+}=v\Lambda_{M}$ and $c_{-}=v\beta$, the latter repeated $M-1$ times. For a normal mode with input variance $c_{k}$, the output variances are $c_{k}+d\tau$ and $1/(4c_{k})$, while the target cross-covariance derivative is $-2(c_{k}+d\tau)$. The target SLD is the sum of the individual mode SLDs, whose zero means remove all cross terms. Equation~\eqref{eq:gaussian_shear_qfim} then gives
\begin{equation}
	\mathcal{Q}_{\bar{\theta};\bar{\theta}}^{(\mathrm{star})} = \sum_{k = 1}^{M}\frac{4(c_{k}+d\tau)^{2}}{(c_{k}+d\tau)/(4c_{k})+1/4} = \sum_{k = 1}^{M}\frac{8c_{k}(c_{k}+d\tau)^{2}}{c_{k}+d\tau/2}. \label{eq:diffusion_star_normal_mode_information}
\end{equation}
The overlap of each local tangent with this target SLD weights the collective mode by $1/M$ and the relative modes together by $(M-1)/M$, because the collective mode vector is $\bm{1}/\sqrt{M}$. The calculated QFIM therefore satisfies
\begin{equation}
	[\mathcal{Q}_{\bm{\theta}}^{(\mathrm{star})}\bm{1}]_{j} = \frac{1}{M}\frac{8c_{+}(c_{+}+d\tau)^{2}}{c_{+}+d\tau/2}+\frac{M-1}{M}\frac{8c_{-}(c_{-}+d\tau)^{2}}{c_{-}+d\tau/2}. \label{eq:diffusion_star_row_sums}
\end{equation}
This value is independent of $j$, so Eq.~\eqref{eq:orthogonality_criterion} makes the entire target information accessible. Substituting $d\tau=2v\chi$ yields
\begin{equation}
	\mathcal{Q}_{\bar{\theta}|\bm{\xi}_{\mathrm{N}}}^{(\mathrm{star,corr})} = q_{0}\left[\frac{\Lambda_{M}(\Lambda_{M}+2\chi)^{2}}{\Lambda_{M}+\chi}+(M-1)\frac{\beta(\beta+2\chi)^{2}}{\beta+\chi}\right]. \label{eq:diffusion_correlated_star_information}
\end{equation}
Setting $\beta=1$ gives the product-star result,
\begin{equation}
	\mathcal{Q}_{\bar{\theta}|\bm{\xi}_{\mathrm{N}}}^{(\mathrm{star,prod})} = Mq_{0}\frac{(1+2\chi)^{2}}{1+\chi}. \label{eq:diffusion_product_star_information}
\end{equation}
At fixed $v$, $\chi$, and $0<\beta<1$, the correlated star has leading information $q_{0}(1-\beta)^{2}M^{2}$, while the product star remains linear in $M$. Together with Eq.~\eqref{eq:diffusion_ccr_information}, these expressions give the curves in Fig.~3(a) of the Letter.

\subsection{Pure attenuation propagation} \label{sec:pure_attenuation}
We now consider displacement sensing with $H_{S}=X$ and propagation generated by
\begin{equation}
	\mathcal{L}_{P}(\rho) = \gamma\left(a\rho a^{\dagger}-\frac{1}{2}\{a^{\dagger}a,\rho\}\right), \label{eq:attenuation_generator}
\end{equation}
where the jump operator $a=(X+\mathrm{i}P)/\sqrt{2}$ and the attenuation rate $\gamma>0$. For moments of the propagated state, the adjoint master equation gives $\mathrm{d}\bm{m}/\mathrm{d}l=-\gamma\bm{m}/2$ and $\mathrm{d}\Sigma/\mathrm{d}l=-\gamma(\Sigma-I/2)$, whose solutions are
\begin{equation}
	\bm{m}[\mathcal{P}_{l}(\rho)] = \mathrm{e}^{-\gamma l/2}\bm{m}[\rho],\qquad \Sigma[\mathcal{P}_{l}(\rho)] = \mathrm{e}^{-\gamma l}\Sigma[\rho]+\frac{1-\mathrm{e}^{-\gamma l}}{2}I. \label{eq:attenuation_moment_channel}
\end{equation}
The sensing interaction shifts $P$ to $P-\theta$ and leaves the covariance unchanged. We write $\eta=\mathrm{e}^{-\gamma\tau}$ for the single-link transmissivity and use the input budget $q_{0}=4v$.

After $M$ links on a cyclic route, the reference covariance is
\begin{equation}
	\Sigma^{(\mathrm{cyc})} = \Sigma[\rho_{0}^{(\mathrm{cyc})}] = \begin{pmatrix}\eta^{M}v+(1-\eta^{M})/2&0\\0&\eta^{M}/(4v)+(1-\eta^{M})/2\end{pmatrix}. \label{eq:attenuation_cyclic_reference}
\end{equation}
A query at position $\ell_{j}^{(s)}=[(j-s)\bmod M]$ is followed by $M-\ell_{j}^{(s)}$ links, including the final return. Its encoded momentum shift is attenuated by these remaining links, giving
\begin{equation}
	\partial_{j}\bm{m}^{(\mathrm{cyc},s)} = \begin{pmatrix}0\\-\eta^{(M-\ell_{j}^{(s)})/2}\end{pmatrix},\qquad \partial_{j}\Sigma^{(\mathrm{cyc},s)} = 0. \label{eq:attenuation_cyclic_tangent_moments}
\end{equation}
Define
\begin{equation}
	D_{M} = \eta^{M}+\frac{q_{0}}{2}(1-\eta^{M}). \label{eq:attenuation_noise_factor}
\end{equation}
The output momentum variance is then $[\Sigma^{(\mathrm{cyc})}]_{22}=D_{M}/q_{0}$. The mean-displacement term in Eq.~\eqref{eq:gaussian_qfim_moments} gives
\begin{equation}
	[\mathcal{Q}_{\bm{\theta}}^{(\mathrm{cyc},s)}]_{jk} = \frac{q_{0}}{D_{M}}\eta^{(M-\ell_{j}^{(s)})/2}\eta^{(M-\ell_{k}^{(s)})/2}. \label{eq:attenuation_cyclic_qfim}
\end{equation}
The first-query tangent is $\mathcal{P}_{\Gamma}(V_{0})$, and Eq.~\eqref{eq:attenuation_cyclic_tangent_moments} makes all local tangents proportional to it,
\begin{equation}
	T_{j}^{(\mathrm{cyc},s)} = \eta^{-\ell_{j}^{(s)}/2}\mathcal{P}_{\Gamma}(V_{0}),\qquad \left\|\mathcal{P}_{\Gamma}(V_{0})\right\|_{\rho_{0}^{(\mathrm{cyc})},\mathrm{SLD}}^{2} = \frac{q_{0}\eta^{M}}{D_{M}}. \label{eq:attenuation_response_factorization}
\end{equation}
For the collective response, introduce the geometric sum
\begin{equation}
	A_{M} = \sum_{\ell = 0}^{M-1}\eta^{\ell/2} = \frac{1-\eta^{M/2}}{1-\sqrt{\eta}}. \label{eq:attenuation_geometric_sum}
\end{equation}
It obeys $\sum_{\ell=0}^{M-1}\eta^{-\ell/2}=\eta^{-(M-1)/2}A_{M}$. Uniform cyclic-route averaging makes the row sums of the CCR QFIM equal. Criterion~\eqref{eq:orthogonality_criterion} therefore gives the accessible information in the factorized form
\begin{align}
	\mathcal{Q}_{\bar{\theta}|\bm{\xi}_{\mathrm{N}}}^{(\mathrm{CCR})} &= \left[\sum_{\ell = 0}^{M-1}\eta^{-\ell/2}\right]^{2}\left\|\mathcal{P}_{\Gamma}(V_{0})\right\|_{\rho_{0}^{(\mathrm{cyc})},\mathrm{SLD}}^{2} \nonumber\\
	&= \left[\sum_{\ell = 0}^{M-1}\eta^{-\ell/2}\right]^{2}\times\frac{q_{0}\eta^{M}}{D_{M}} = \frac{q_{0}\eta A_{M}^{2}}{D_{M}}. \label{eq:attenuation_ccr_information}
\end{align}
The first factor is the route-depth enhancement, since $\eta^{-\ell/2}=\mathrm{e}^{\Omega\ell\tau}$ with $\Omega=\gamma/2$. The second is the input information retained after total propagation. Substituting $A_{M}$ and $D_{M}$ recovers Eq.~(16) of the Letter. The remaining factor $\eta$ includes attenuation on the return link, which follows even the last sensing query.

For fixed routing, all local tangents are proportional to the same momentum-displacement tangent. When $0<\eta<1$ and $M\ge2$, their coefficients differ, so a nuisance tangent difference already spans the target direction. Thus
\begin{equation}
	\mathcal{Q}_{\bar{\theta}|\bm{\xi}_{\mathrm{N}}}^{(\mathrm{cyc},s)} = 0 \qquad(0 < \eta < 1,\ M \ge 2). \label{eq:attenuation_fixed_information}
\end{equation}
At $\eta=1$, all responses coincide and both cyclic protocols recover $M^{2}q_{0}$, with $A_{M}$ understood as $M$.

For the cyclic input-response expansion, the nested commutators $\mathcal{C}_{r}=(-\gamma/2)^{r}\mathcal{H}_{S}$ gives a nonterminating noncommutative hierarchy $R=\infty$ and the response-growth ratio $\Omega=\gamma/2$. Summing the input-response expansion in Eq.~\eqref{eq:cyclic_local_tangents} gives the multiplier $\mathrm{e}^{\gamma l_{j}^{(s)}/2}=\eta^{-\ell_{j}^{(s)}/2}$ in Eq.~\eqref{eq:attenuation_response_factorization}. It compensates part of the bare-tangent amplitude attenuation $\eta^{M/2}$, giving the physical displacement coefficient $\eta^{(M-\ell_{j}^{(s)})/2}$. Later queries experience less remaining attenuation, and CCR makes their collective response available to the average-parameter estimate.

On the star, each sensing query follows one attenuating branch. The full reference covariance is
\begin{equation}
	\Sigma^{(\mathrm{star})} = \Sigma[\rho_{0}^{(\mathrm{star})}] = \begin{pmatrix}\eta C_{X}+\frac{1-\eta}{2}I&0\\0&\frac{\eta}{4}C_{X}^{-1}+\frac{1-\eta}{2}I\end{pmatrix}. \label{eq:attenuation_star_reference}
\end{equation}
Only momentum means change, with $(\partial_{j}\bm{m}^{(\mathrm{star})})_{M+k}=-\delta_{jk}$, and all covariance derivatives vanish. Equations~\eqref{eq:gaussian_sld_ansatz} and~\eqref{eq:gaussian_qfim_moments} consequently give the full QFIM and SLDs,
\begin{equation}
	\mathcal{Q}_{\bm{\theta}}^{(\mathrm{star})} = \left[\frac{\eta}{4}C_{X}^{-1}+\frac{1-\eta}{2}I\right]^{-1},\qquad L_{j} = -\sum_{k = 1}^{M}[\mathcal{Q}_{\bm{\theta}}^{(\mathrm{star})}]_{jk}P_{k}. \label{eq:attenuation_star_qfim}
\end{equation}
Since $C_{X}\bm{1}=v\Lambda_{M}\bm{1}$, this QFIM has $\bm{1}$ as an eigenvector with eigenvalue $[\eta/(4v\Lambda_{M})+(1-\eta)/2]^{-1}$. Equation~\eqref{eq:orthogonality_criterion} establishes target--nuisance orthogonality and gives
\begin{equation}
	\mathcal{Q}_{\bar{\theta}|\bm{\xi}_{\mathrm{N}}}^{(\mathrm{star,corr})} = \frac{M}{\eta/(4v\Lambda_{M})+(1-\eta)/2} = \frac{Mq_{0}\Lambda_{M}}{\eta+\frac{q_{0}}{2}(1-\eta)\Lambda_{M}}. \label{eq:attenuation_correlated_star_information}
\end{equation}
The product case $\beta=1$ gives
\begin{equation}
	\mathcal{Q}_{\bar{\theta}|\bm{\xi}_{\mathrm{N}}}^{(\mathrm{star,prod})} = \frac{Mq_{0}}{\eta+\frac{q_{0}}{2}(1-\eta)}. \label{eq:attenuation_product_star_information}
\end{equation}
These expressions give the star curves in Fig.~3(b) of the Letter. The SLDs are linear in commuting momentum quadratures, so momentum homodyne detection attains their QFIM. On each cyclic route, the same mean-shift calculation applies, and momentum homodyne with uniform route sampling attains the CCR information.

The two gains compared in Fig.~4 of the Letter follow directly from the preceding expressions,
\begin{align}
	\frac{\mathcal{Q}_{\bar{\theta}|\bm{\xi}_{\mathrm{N}}}^{(\mathrm{CCR})}}{M^{2}q_{0}} &= \frac{\eta A_{M}^{2}}{M^{2}D_{M}}, \label{eq:attenuation_benchmark_gain}\\
	\frac{\mathcal{Q}_{\bar{\theta}|\bm{\xi}_{\mathrm{N}}}^{(\mathrm{CCR})}}{\mathcal{Q}_{\bar{\theta}|\bm{\xi}_{\mathrm{N}}}^{(\mathrm{star,corr})}} &= \frac{\eta A_{M}^{2}\left[\eta+\frac{q_{0}}{2}(1-\eta)\Lambda_{M}\right]}{M\Lambda_{M}D_{M}}. \label{eq:attenuation_correlated_star_gain}
\end{align}
To see how an advantage arises for $q_{0}<1$, expand the first ratio at fixed $M$ for weak single-link attenuation. With $\eta=\mathrm{e}^{-\gamma\tau}$,
\begin{equation}
	\frac{\mathcal{Q}_{\bar{\theta}|\bm{\xi}_{\mathrm{N}}}^{(\mathrm{CCR})}}{M^{2}q_{0}} = 1+\frac{\gamma\tau}{2}\left[(1-q_{0})M-1\right]+O\!\left((\gamma\tau)^{2}\right). \label{eq:attenuation_weak_link_gain}
\end{equation}
For any $q_{0}<1$, choosing $M>1/(1-q_{0})$ makes the leading correction positive, so sufficiently weak single-link attenuation yields a gain over $M^{2}q_{0}$. The exact ratios in Eqs.~\eqref{eq:attenuation_benchmark_gain} and~\eqref{eq:attenuation_correlated_star_gain} determine the finite sensor-number intervals in which CCR exceeds the respective benchmarks.

At fixed $0<\eta<1$, increasing the sensor number also increases the total attenuation. Equation~\eqref{eq:attenuation_ccr_information} gives
\begin{equation}
	\lim_{M\to\infty}\mathcal{Q}_{\bar{\theta}|\bm{\xi}_{\mathrm{N}}}^{(\mathrm{CCR})} = \frac{2\eta}{(1-\sqrt{\eta})^{2}}. \label{eq:attenuation_ccr_saturation}
\end{equation}
Thus the CCR information saturates, and its gain relative to $M^{2}q_{0}$ eventually vanishes. For fixed $0<\beta<1$, the correlated star instead has leading information $2M/(1-\eta)$, while the product star is linear in $M$ by Eq.~\eqref{eq:attenuation_product_star_information}. These limits explain why the attenuation advantage in the Letter occurs over a finite range of network sizes.

\subsection{Squeezed-environment attenuation propagation} \label{sec:squeezed_environment}
Under vacuum attenuation, the finite-size advantage in Supplementary Note 4.3 favors small input budgets. The noise factor $D_{M}$ in the denominator of Eq.~\eqref{eq:attenuation_ccr_information} grows with $q_{0}$, reducing the retained fraction $\eta^{M}/D_{M}$ of the input information. Physically, increasing $q_{0}=4v$ reduces the input momentum variance $1/q_{0}$, so the same vacuum noise removes a larger fraction of the available displacement information. As discussed in the Letter, squeezing the link environments along the encoded momentum displacement reduces this added noise and extends the enhancement to larger input budgets.

We retain $H_{S}=X$ and the Gaussian inputs of Supplementary Note 4.1. Squeezed-environment attenuation is generated by
\begin{equation}
	\mathcal{L}_{P}(\rho) = \gamma\left(\tilde{a}\rho\tilde{a}^{\dagger}-\frac{1}{2}\{\tilde{a}^{\dagger}\tilde{a},\rho\}\right), \label{eq:squeezed_attenuation_generator}
\end{equation}
where the squeezed jump operator takes the form
\begin{equation}
	\tilde{a} = a\cosh r_{\mathrm{E}}-a^{\dagger}\sinh r_{\mathrm{E}} = \frac{\mathrm{e}^{-r_{\mathrm{E}}}X+\mathrm{i}\mathrm{e}^{r_{\mathrm{E}}}P}{\sqrt{2}}, \label{eq:squeezed_jump_operator}
\end{equation}
with $[\tilde{a},\tilde{a}^{\dagger}]=1$. Here $r_{\mathrm{E}}\ge0$ specifies the environment squeezing along the encoded momentum displacement, and $\tilde{a}$ is the Bogoliubov-transformed annihilation operator acting on the probe mode. At $r_{\mathrm{E}}=0$, $\tilde{a}=a$, and Eq.~\eqref{eq:squeezed_attenuation_generator} reduces to the vacuum-attenuation generator in Eq.~\eqref{eq:attenuation_generator}.

For moments of the propagated state, the adjoint master equation gives $\mathrm{d}\bm{m}/\mathrm{d}l=-\gamma\bm{m}/2$ and $\mathrm{d}\Sigma/\mathrm{d}l=-\gamma(\Sigma-\Sigma_{\mathrm{E}})$, where the stationary covariance is
\begin{equation}
	\Sigma_{\mathrm{E}} = \frac{1}{2}\begin{pmatrix}\mathrm{e}^{2r_{\mathrm{E}}}&0\\0&\mathrm{e}^{-2r_{\mathrm{E}}}\end{pmatrix}. \label{eq:squeezed_environment_covariance}
\end{equation}
Integrating these equations gives the Gaussian moment channel
\begin{equation}
	\bm{m}[\mathcal{P}_{l}(\rho)] = \mathrm{e}^{-\gamma l/2}\bm{m}[\rho],\qquad \Sigma[\mathcal{P}_{l}(\rho)] = \mathrm{e}^{-\gamma l}\Sigma[\rho]+(1-\mathrm{e}^{-\gamma l})\Sigma_{\mathrm{E}}. \label{eq:squeezed_attenuation_moment_channel}
\end{equation}
The mean response has the same attenuation as in Supplementary Note 4.3, while the added momentum noise is reduced by $\mathrm{e}^{-2r_{\mathrm{E}}}$.

For an optical link of transmissivity $\eta=\mathrm{e}^{-\gamma\tau}$, this channel can be implemented by a beam splitter coupling the probe to a fresh environment mode prepared in the squeezed-vacuum state $\rho_{\mathrm{E}}$ with zero mean and $\Sigma[\rho_{\mathrm{E}}]=\Sigma_{\mathrm{E}}$,
\begin{equation}
	X_{\mathrm{out}} = \sqrt{\eta}X_{\mathrm{in}}+\sqrt{1-\eta}X_{\mathrm{E}},\qquad P_{\mathrm{out}} = \sqrt{\eta}P_{\mathrm{in}}+\sqrt{1-\eta}P_{\mathrm{E}}. \label{eq:squeezed_environment_beamsplitter}
\end{equation}
The joint input is $\rho\otimes\rho_{\mathrm{E}}$. Tracing out the environment output gives Eq.~\eqref{eq:squeezed_attenuation_moment_channel} at $l=\tau$. Independent environment modes with a common squeezing phase make successive links compose into the same channel at their total depth. The same $\eta$ and $r_{\mathrm{E}}$ are used on every link of all compared protocols.

For a cyclic route with total depth $\Gamma=M\tau$, Eq.~\eqref{eq:squeezed_attenuation_moment_channel} gives the reference covariance
\begin{equation}
	\Sigma^{(\mathrm{cyc})} = \begin{pmatrix}\eta^{M}v+\frac{1-\eta^{M}}{2}\mathrm{e}^{2r_{\mathrm{E}}}&0\\0&\frac{\eta^{M}}{4v}+\frac{1-\eta^{M}}{2}\mathrm{e}^{-2r_{\mathrm{E}}}\end{pmatrix}. \label{eq:squeezed_cyclic_reference}
\end{equation}
We define the corresponding noise factor by
\begin{equation}
	D_{M}^{(\mathrm{sq})} = \eta^{M}+\frac{q_{0}}{2}\mathrm{e}^{-2r_{\mathrm{E}}}(1-\eta^{M}), \label{eq:squeezed_noise_factor}
\end{equation}
so that $[\Sigma^{(\mathrm{cyc})}]_{22}=D_{M}^{(\mathrm{sq})}/q_{0}$. The input budget remains $q_{0}=4v$. Since the environment changes the covariance noise but preserves the mean drift, the local moment responses are
\begin{equation}
	\partial_{j}\bm{m}^{(\mathrm{cyc},s)} = \begin{pmatrix}0\\-\eta^{(M-\ell_{j}^{(s)})/2}\end{pmatrix},\qquad \partial_{j}\Sigma^{(\mathrm{cyc},s)} = 0. \label{eq:squeezed_cyclic_tangent_moments}
\end{equation}
Here $\ell_{j}^{(s)}=[(j-s)\bmod M]$, and the remaining $M-\ell_{j}^{(s)}$ links include the final return. Substituting into Eq.~\eqref{eq:gaussian_qfim_moments} gives
\begin{equation}
	[\mathcal{Q}_{\bm{\theta}}^{(\mathrm{cyc},s)}]_{jk} = \frac{q_{0}}{D_{M}^{(\mathrm{sq})}}\eta^{(M-\ell_{j}^{(s)})/2}\eta^{(M-\ell_{k}^{(s)})/2}. \label{eq:squeezed_cyclic_qfim}
\end{equation}
The local tangents obey the same proportionality $T_{j}^{(\mathrm{cyc},s)}=\eta^{-\ell_{j}^{(s)}/2}\mathcal{P}_{\Gamma}(V_{0})$ as in Eq.~\eqref{eq:attenuation_response_factorization}. Uniform route averaging makes the CCR QFIM row sums equal, so Eq.~\eqref{eq:orthogonality_criterion} gives the accessible information
\begin{align}
	\mathcal{Q}_{\bar{\theta}|\bm{\xi}_{\mathrm{N}}}^{(\mathrm{CCR})} & = \left[\sum_{\ell = 0}^{M-1}\eta^{-\ell/2}\right]^{2}\left\|\mathcal{P}_{\Gamma}(V_{0})\right\|_{\rho_{0}^{(\mathrm{cyc})},\mathrm{SLD}}^{2} \nonumber\\
	& = \left[\sum_{\ell = 0}^{M-1}\eta^{-\ell/2}\right]^{2}\times\frac{q_{0}\eta^{M}}{D_{M}^{(\mathrm{sq})}} = \frac{q_{0}\eta A_{M}^{2}}{D_{M}^{(\mathrm{sq})}}, \label{eq:squeezed_ccr_information}
\end{align}
where $A_{M}$ is defined in Eq.~\eqref{eq:attenuation_geometric_sum}. This separates the squared collective route-depth response from the propagated bare-sensing information. The cyclic response hierarchy remains $\mathcal{C}_{r}=(-\gamma/2)^{r}\mathcal{H}_{S}$, with $R=\infty$ and $\Omega=\gamma/2$. Environment squeezing increases the retained-information factor by reducing the noise in $D_{M}^{(\mathrm{sq})}$. For fixed routing, the unequal local response coefficients still make the target direction a nuisance direction, so the partial QFI vanishes for $0<\eta<1$ and $M\ge2$.

For the star network, each branch propagates before sensing, and the reference covariance becomes
\begin{equation}
	\Sigma^{(\mathrm{star})} = \begin{pmatrix}\eta C_{X}+\frac{1-\eta}{2}\mathrm{e}^{2r_{\mathrm{E}}}I&0\\0&\frac{\eta}{4}C_{X}^{-1}+\frac{1-\eta}{2}\mathrm{e}^{-2r_{\mathrm{E}}}I\end{pmatrix}. \label{eq:squeezed_star_reference}
\end{equation}
The derivatives remain $(\partial_{j}\bm{m}^{(\mathrm{star})})_{M+k}=-\delta_{jk}$ and $\partial_{j}\Sigma^{(\mathrm{star})}=0$. The mean-response term of Eq.~\eqref{eq:gaussian_qfim_moments} therefore gives
\begin{equation}
	\mathcal{Q}_{\bm{\theta}}^{(\mathrm{star})} = \left[\frac{\eta}{4}C_{X}^{-1}+\frac{1-\eta}{2}\mathrm{e}^{-2r_{\mathrm{E}}}I\right]^{-1}. \label{eq:squeezed_star_qfim}
\end{equation}
Since $C_{X}\bm{1}=v\Lambda_{M}\bm{1}$, every row of this QFIM sums to $[\eta/(4v\Lambda_{M})+\mathrm{e}^{-2r_{\mathrm{E}}}(1-\eta)/2]^{-1}$. Equation~\eqref{eq:orthogonality_criterion} then establishes target--nuisance orthogonality and yields
\begin{equation}
	\mathcal{Q}_{\bar{\theta}|\bm{\xi}_{\mathrm{N}}}^{(\mathrm{star,corr})} = \frac{Mq_{0}\Lambda_{M}}{\eta+\frac{q_{0}}{2}\mathrm{e}^{-2r_{\mathrm{E}}}(1-\eta)\Lambda_{M}}. \label{eq:squeezed_correlated_star_information}
\end{equation}
Setting $\beta=1$, and hence $\Lambda_{M}=1$, gives
\begin{equation}
	\mathcal{Q}_{\bar{\theta}|\bm{\xi}_{\mathrm{N}}}^{(\mathrm{star,prod})} = \frac{Mq_{0}}{\eta+\frac{q_{0}}{2}\mathrm{e}^{-2r_{\mathrm{E}}}(1-\eta)}. \label{eq:squeezed_product_star_information}
\end{equation}
The SLDs remain linear combinations of commuting momentum quadratures. Momentum homodyne detection therefore attains the star QFIM and, with uniform route sampling, the CCR information.

The gains over the quadratic benchmark and the correlated star follow as
\begin{align}
	\frac{\mathcal{Q}_{\bar{\theta}|\bm{\xi}_{\mathrm{N}}}^{(\mathrm{CCR})}}{M^{2}q_{0}} & = \frac{\eta A_{M}^{2}}{M^{2}D_{M}^{(\mathrm{sq})}}, \label{eq:squeezed_benchmark_gain}\\
	\frac{\mathcal{Q}_{\bar{\theta}|\bm{\xi}_{\mathrm{N}}}^{(\mathrm{CCR})}}{\mathcal{Q}_{\bar{\theta}|\bm{\xi}_{\mathrm{N}}}^{(\mathrm{star,corr})}} & = \frac{\eta A_{M}^{2}\left[\eta+\frac{q_{0}}{2}\mathrm{e}^{-2r_{\mathrm{E}}}(1-\eta)\Lambda_{M}\right]}{M\Lambda_{M}D_{M}^{(\mathrm{sq})}}. \label{eq:squeezed_correlated_star_gain}
\end{align}
For fixed $0<\eta<1$ and $M\ge2$, the first ratio exceeds unity precisely when
\begin{equation}
	q_{0}\mathrm{e}^{-2r_{\mathrm{E}}} < \frac{2\left[\eta A_{M}^{2}/M^{2}-\eta^{M}\right]}{1-\eta^{M}}. \label{eq:squeezed_exact_advantage}
\end{equation}
This condition determines the environment squeezing needed for a chosen link transmissivity and sensor number. Expanding $\eta=\mathrm{e}^{-\gamma\tau}$ at fixed $M$ gives
\begin{equation}
	\frac{\mathcal{Q}_{\bar{\theta}|\bm{\xi}_{\mathrm{N}}}^{(\mathrm{CCR})}}{M^{2}q_{0}} = 1+\frac{\gamma\tau}{2}\left[\left(1-q_{0}\mathrm{e}^{-2r_{\mathrm{E}}}\right)M-1\right]+O\!\left((\gamma\tau)^{2}\right). \label{eq:squeezed_weak_link_gain}
\end{equation}
For any fixed input budget $q_{0}$, finite environment squeezing can make $q_{0}\mathrm{e}^{-2r_{\mathrm{E}}}<1$. Choosing $M>[1-q_{0}\mathrm{e}^{-2r_{\mathrm{E}}}]^{-1}$ then makes the leading correction positive, so sufficiently weak single-link attenuation produces a gain over $M^{2}q_{0}$. The source budget remains fixed while the engineered environment allows more of that information to survive propagation.

\begin{figure}[htb]
	\centering
	\includegraphics[width=\linewidth]{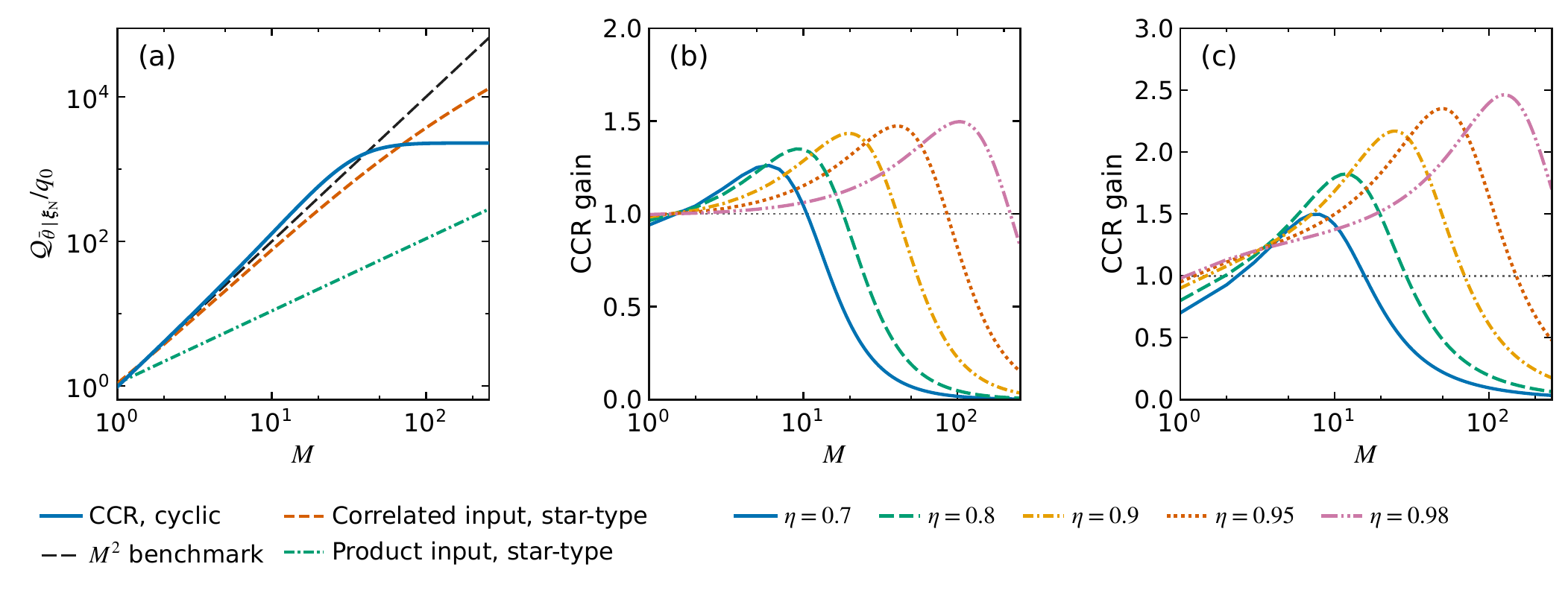}
	\caption{\label{fig:squeezed_environment} Accessible information under squeezed-environment attenuation with $H_{S}=X$, $v=1.5$, $\beta=1/4$, and $r_{\mathrm{E}}=1.5$. (a) Normalized partial QFI $\mathcal{Q}_{\bar{\theta}|\bm{\xi}_{\mathrm{N}}}/q_{0}$ for CCR, the correlated star, and the product star at $\eta=0.9$, together with the normalized quadratic benchmark $M^{2}$. (b) CCR gain over $M^{2}q_{0}$. (c) CCR gain over the correlated Gaussian star. Curves in (b) and (c) use $\eta=0.7,0.8,0.9,0.95,0.98$, and horizontal dotted lines mark unit gain. All protocols use the same link transmissivity and environment squeezing.}
\end{figure}

Figure~\ref{fig:squeezed_environment} illustrates this enhancement for $v=1.5$, $\beta=1/4$, and $r_{\mathrm{E}}=1.5$. Here $q_{0}=6$, while $q_{0}\mathrm{e}^{-2r_{\mathrm{E}}}\simeq0.299$. At $\eta=0.9$, CCR exceeds both the quadratic benchmark and the correlated star for $2\le M\le40$. At $M=16$, the respective gains are approximately $1.41$ and $2.00$. The remaining panels show how the advantage window extends as the link transmissivity increases.

At fixed $\eta<1$ and finite $r_{\mathrm{E}}$, the total attenuation still grows with $M$, and Eq.~\eqref{eq:squeezed_ccr_information} gives
\begin{equation}
	\lim_{M\to\infty}\mathcal{Q}_{\bar{\theta}|\bm{\xi}_{\mathrm{N}}}^{(\mathrm{CCR})} = \frac{2\mathrm{e}^{2r_{\mathrm{E}}}\eta}{(1-\sqrt{\eta})^{2}}. \label{eq:squeezed_ccr_saturation}
\end{equation}
Environment squeezing raises this saturation value and extends the finite-size enhancement by retaining more input information.

\section{Imperfect network topologies} \label{sec:unequal_depths}
Uniform route sampling gives every sensor the same set of preceding depths on an equal-depth cycle. Unequal link depths break this balance and can reintroduce target--nuisance overlap. At fixed input and total depth $\Gamma$, the calibrated link depths are $\tau_{j}=\bar{\tau}+\epsilon_{j}$ with $\bar{\tau}=\Gamma/M$ and $\sum_{j=1}^{M}\epsilon_{j}=0$. We define the relative depth variation
\begin{equation}
	\delta_{\tau}^{2} = \frac{1}{M}\sum_{j = 1}^{M}\left(\frac{\epsilon_{j}}{\bar{\tau}}\right)^{2}. \label{eq:relative_depth_variation}
\end{equation}
Each route traverses the same links once, so the semigroup property gives the common reference state $\rho_{0}^{(\mathrm{cyc})}=\mathcal{P}_{\Gamma}(\rho_{\mathrm{in}}^{(\mathrm{cyc})})$. With uniform route sampling and the label retained, $\rho_{0}^{(\mathrm{CCR})}=\rho_{\mathrm{con}}\otimes\rho_{0}^{(\mathrm{cyc})}$ is also independent of the layout. The SLD metrics thus stay fixed as the depths vary.

At position $\ell=0,\dots,M-1$ on the route starting at $s$, the preceding depth is
\begin{equation}
	l_{s+\ell}^{(s)} = \ell\bar{\tau}+\Delta l_{s,\ell}, \label{eq:unequal_preceding_depths}
\end{equation}
where $\Delta l_{s,\ell}=\sum_{k=0}^{\ell-1}\epsilon_{s+k}$ with cyclic indices and an empty sum at $\ell=0$. By Cauchy--Schwarz, $|\Delta l_{s,\ell}|\le\Gamma\delta_{\tau}$. At fixed $\ell$, summing over starting sensors counts each link $\ell$ times, giving
\begin{equation}
	\sum_{s = 1}^{M}\Delta l_{s,\ell} = \sum_{k = 0}^{\ell-1}\sum_{s = 1}^{M}\epsilon_{s+k} = \ell\sum_{j = 1}^{M}\epsilon_{j} = 0. \label{eq:unequal_depth_cancellation}
\end{equation}

Let $T(l)$ denote the local tangent in Eq.~\eqref{eq:cyclic_local_tangents} at preceding depth $l$ and fixed $\Gamma$. We assume it is twice continuously differentiable in the SLD norm near the equal-depth query positions. The common target tangent at equal depths is $T_{\mathrm{eq}}=\sum_{\ell=0}^{M-1}T(\ell\bar{\tau})$. Taylor expanding each local tangent and summing along the route gives
\begin{equation}
	\Delta T_{s} := T_{\bar{\theta}}^{(\mathrm{cyc},s)}(\bm{\epsilon})-T_{\mathrm{eq}} = \sum_{\ell = 0}^{M-1} T'(\ell\bar{\tau})\Delta l_{s,\ell}+O(\delta_{\tau}^{2}). \label{eq:unequal_target_corrections}
\end{equation}
Thus $\Delta T_{s}=O(\delta_{\tau})$ in the SLD norm. By Eq.~\eqref{eq:unequal_depth_cancellation}, the linear terms cancel across routes and $\sum_{s}\Delta T_{s}=O(\delta_{\tau}^{2})$. The retained-label metric in Eq.~\eqref{eq:retained_label_sld_metric} then gives
\begin{align}
	\mathcal{Q}_{\bar{\theta};\bar{\theta}}^{(\mathrm{CCR})}(\bm{\epsilon})
	&= \frac{1}{M}\sum_{s = 1}^{M}\left\|T_{\mathrm{eq}}+\Delta T_{s}\right\|_{\rho_{0}^{(\mathrm{cyc})},\mathrm{SLD}}^{2} \nonumber\\
	&= \mathcal{Q}_{\mathrm{eq}}+\frac{2}{M}\left\langle T_{\mathrm{eq}},\sum_{s = 1}^{M}\Delta T_{s}\right\rangle_{\rho_{0}^{(\mathrm{cyc})},\mathrm{SLD}}+\frac{1}{M}\sum_{s = 1}^{M}\|\Delta T_{s}\|_{\rho_{0}^{(\mathrm{cyc})},\mathrm{SLD}}^{2} \nonumber\\
	&= \mathcal{Q}_{\mathrm{eq}}+O(\delta_{\tau}^{2}), \label{eq:unequal_potential_expansion}
\end{align}
where $\mathcal{Q}_{\mathrm{eq}}=\|T_{\mathrm{eq}}\|_{\rho_{0}^{(\mathrm{cyc})},\mathrm{SLD}}^{2}$ is fully accessible by Supplementary Note~3.

The partial QFI follows by projecting the CCR target tangent away from the nuisance space, as in Eq.~\eqref{eq:partial_projection}. When the nuisance space has constant dimension, the tangents forming a basis at equal depths stay independent and span the perturbed space. Their Gram matrix stays invertible, so the projector varies smoothly and $\Pi_{\mathcal{N}(\bm{\epsilon})}-\Pi_{\mathcal{N}(\bm{0})}=O(\delta_{\tau})$ in operator norm. The target tangent also changes by $O(\delta_{\tau})$ in the retained-label SLD norm. Since $\Pi_{\mathcal{N}(\bm{0})}T_{\bar{\theta}}^{(\mathrm{CCR})}(\bm{0})=0$, we obtain
\begin{align}
	\Pi_{\mathcal{N}(\bm{\epsilon})}T_{\bar{\theta}}^{(\mathrm{CCR})}(\bm{\epsilon})
	& = [\Pi_{\mathcal{N}(\bm{\epsilon})}-\Pi_{\mathcal{N}(\bm{0})}]T_{\bar{\theta}}^{(\mathrm{CCR})}(\bm{0}) \nonumber\\
	&\quad+\Pi_{\mathcal{N}(\bm{\epsilon})}[T_{\bar{\theta}}^{(\mathrm{CCR})}(\bm{\epsilon})-T_{\bar{\theta}}^{(\mathrm{CCR})}(\bm{0})]
	= O(\delta_{\tau}). \label{eq:unequal_projection_loss}
\end{align}
The information removed by this projection is its squared SLD norm and is therefore $O(\delta_{\tau}^{2})$. At fixed $M$ and $\Gamma$, subtracting this loss from Eq.~\eqref{eq:unequal_potential_expansion} gives, for $\mathcal{Q}_{\mathrm{eq}}>0$,
\begin{equation}
	\frac{\mathcal{Q}_{\bar{\theta}|\bm{\xi}_{\mathrm{N}}}^{(\mathrm{CCR})}(\bm{\epsilon})}{\mathcal{Q}_{\mathrm{eq}}} = 1+O(\delta_{\tau}^{2}). \label{eq:unequal_quadratic_stability}
\end{equation}

The quadratic correction can be evaluated explicitly in the two noisy examples. Their equal-depth CCR QFIMs are full rank at nonzero propagation strength, so the nuisance dimension is stable under small depth changes. The End Matter gives the exact ratios for diffusion ($\chi=d\bar{\tau}/2v>0$) and attenuation ($\gamma>0$),
\begin{align}
	\frac{\mathcal{Q}_{D}}{\mathcal{Q}_{D,\mathrm{eq}}} & = \frac{\left[1-\frac{\chi\delta_{\tau}^{2}}{1+\chi(M-1)}\right]^{2}}{1+\delta_{\tau}^{2}}, \label{eq:unequal_diffusion_ratio}\\
	\frac{\mathcal{Q}_{A}}{\mathcal{Q}_{A,\mathrm{eq}}} & = \frac{M(\mathrm{e}^{\gamma\bar{\tau}/2}-1)^{2}}{\sum_{j = 1}^{M}(\mathrm{e}^{\gamma\tau_{j}/2}-1)^{2}}. \label{eq:unequal_attenuation_ratio}
\end{align}
For diffusion, the numerator contributes $-2\chi\delta_{\tau}^{2}/[1+\chi(M-1)]$, and the reciprocal denominator contributes $-\delta_{\tau}^{2}$. Together they give
\begin{equation}
	\frac{\mathcal{Q}_{D}}{\mathcal{Q}_{D,\mathrm{eq}}} = 1-\left[1+\frac{2\chi}{1+\chi(M-1)}\right]\delta_{\tau}^{2}+O(\delta_{\tau}^{4}). \label{eq:unequal_diffusion_small_variation}
\end{equation}
For attenuation, expanding the denominator of Eq.~\eqref{eq:unequal_attenuation_ratio} about $\bar{\tau}$ gives
\begin{align}
	\sum_{j = 1}^{M}(\mathrm{e}^{\gamma\tau_{j}/2}-1)^{2}
	& = M(\mathrm{e}^{\gamma\bar{\tau}/2}-1)^{2}+\gamma\mathrm{e}^{\gamma\bar{\tau}/2}(\mathrm{e}^{\gamma\bar{\tau}/2}-1)\sum_{j = 1}^{M}\epsilon_{j} \nonumber\\
	&\quad+\frac{\gamma^{2}}{4}\mathrm{e}^{\gamma\bar{\tau}/2}(2\mathrm{e}^{\gamma\bar{\tau}/2}-1)\sum_{j = 1}^{M}\epsilon_{j}^{2}+O(\delta_{\tau}^{3}). \label{eq:unequal_attenuation_denominator_expansion}
\end{align}
The linear term vanishes and $\sum_{j}\epsilon_{j}^{2}=M\bar{\tau}^{2}\delta_{\tau}^{2}$. Taking the reciprocal yields
\begin{equation}
	\frac{\mathcal{Q}_{A}}{\mathcal{Q}_{A,\mathrm{eq}}} = 1-\frac{(\gamma\bar{\tau})^{2}\mathrm{e}^{\gamma\bar{\tau}/2}(2\mathrm{e}^{\gamma\bar{\tau}/2}-1)}{4(\mathrm{e}^{\gamma\bar{\tau}/2}-1)^{2}}\delta_{\tau}^{2}+O(\delta_{\tau}^{3}). \label{eq:unequal_attenuation_small_variation}
\end{equation}
Both leading corrections are negative. At a given $\delta_{\tau}$, the diffusion ratio is the same for all layouts. Higher depth moments enter the attenuation ratio beyond quadratic order and produce a spread around the sample means in Fig.~5 of the Letter. The End Matter describes the sampling and Gaussian QFIM calculation. At fixed $\chi>0$ and bounded $\delta_{\tau}$, Eq.~\eqref{eq:unequal_diffusion_ratio} preserves the $\Theta(M^{3})$ scaling.

For $R=1$, the local tangent is affine in the preceding depth, so bidirectional causal routing (BCR) can remove the dependence on the individual link depths. As described in the End Matter, the forward route queries the starting sensor before departure and the reverse route queries it on returning. The two directions use the same link channels and have complementary preceding depths $l_{j}^{(+)}+l_{j}^{(-)}=\Gamma$. Averaging with equal weights and discarding the direction label gives identical local tangents, so the nuisance tangents vanish. The resulting partial QFI is
\begin{equation}
	\mathcal{Q}_{\bar{\theta}|\bm{\xi}_{\mathrm{N}}}^{(\mathrm{BCR})} = M^{2}\left\|\mathcal{P}_{\Gamma}(V_{0})-\frac{\Gamma}{2}\mathcal{P}_{\Gamma}(V_{1})\right\|_{\rho_{0}^{(\mathrm{cyc})},\mathrm{SLD}}^{2}. \label{eq:unequal_bcr_information}
\end{equation}
For random-displacement propagation, this is $M^{2}q_{0}[1+d\Gamma/(2v)]$ and gives cubic scaling at fixed mean link depth.

\bibliography{bibliographyS}